\documentclass[twocolumn]{aastex631}
\usepackage{amsmath}
\usepackage{graphicx}
\graphicspath{{figures/}}

\newcommand{\trise}{t_{1/2,\mathrm{rise}}}
\newcommand{\tfade}{t_{1/2,\mathrm{fade}}}
\newcommand{\Tlocal}{T_{\rm local}}
\newcommand{\Tgrad}{T_{\rm grad}}
\newcommand{\Tsubtype}{T_{\rm subtype}}

\begin{document}

\title{Searching for High-Energy Neutrinos in Stripped-Envelope Supernova Light-Curve Space}

\author[0000-0002-2898-6532]{Sheng~Yang}
\affiliation{Institute for Gravitational Wave Astronomy, Henan Academy of Sciences, Zhengzhou 450046, Henan, China}
\email{sheng.yang@hnas.ac.cn}

\begin{abstract}
Most searches for high-energy neutrinos from supernovae combine sources by spectroscopic class. That choice is physically motivated, but it assumes that the properties controlling neutrino production respect those class boundaries. We test a different possibility using 241 stripped-envelope and related hydrogen-poor transients from the Zwicky Transient Facility Bright Transient Survey: whether neutrino evidence is organized in a simple light curve space defined by peak absolute magnitude and half-rise and half-fade timescales. The spectroscopic subtypes overlap strongly in this space, although nearby objects are more likely than chance to share a subtype. We use time-dependent likelihoods from the public IceCube IceTracks-DR2 data to test three prespecified population geometries: localized structure, a continuous gradient, and spectroscopic subtype. Injection tests in score space show that the most sensitive statistic depends on the geometry of the signal population, and that a localized search can outperform a subtype statistic for compact populations that cut across class boundaries. The data show no significant excess, with global probabilities of $p=0.539$, $0.852$, and $0.326$, respectively. A supplementary stack excludes $2\times10^{49}$ erg per SN at the nominal 90\% level on the tested grid for our reference model of equal emission in muon neutrinos and antineutrinos. These null results do not rule out high-energy neutrino production by stripped-envelope supernovae. Source coordinates tied more directly to circumstellar structure, shock dynamics, or central engine activity may therefore be more informative for future searches.
\end{abstract}


\section{Introduction}
\label{sec:intro}

The detection of a diffuse astrophysical flux of TeV--PeV neutrinos by IceCube established high-energy neutrino astronomy as a direct probe of cosmic accelerators \citep{Aartsen2013,Ahlers2018,Meszaros2017,Kurahashi2022}.
Multimessenger observations of TXS~0506+056 and evidence for neutrino emission from NGC~1068 demonstrate that at least part of the high-energy neutrino sky can be associated with identifiable extragalactic sources \citep{Aartsen2018a,Aartsen2018b,Abbasi2022}.
The source census nevertheless remains incomplete, and a substantial fraction of the diffuse astrophysical neutrino flux is not yet assigned to known populations \citep{Kurahashi2022}.
Transient sources provide an important route to identifying additional contributors because a restricted temporal window can suppress the atmospheric background, while contemporaneous electromagnetic observations provide independent information about the physical conditions surrounding particle acceleration \citep{Meszaros2017,MuraseBartos2019}.

Core-collapse supernovae are natural candidates in this context because several mechanisms can produce high-energy neutrinos while the accompanying high-energy photons are weak, absorbed, or geometrically suppressed \citep{Tamborra2018,MuraseBartos2019}.
Fast shocks propagating through dense circumstellar material can accelerate hadrons and produce neutrinos through inelastic proton-proton interactions \citep{Murase2014,Petropoulou2017,Murase2019,Fang2020,Murase2024}.
Neutrinos may also be produced in relativistic or mildly relativistic outflows that are weak, viewed off axis, or choked before escaping the progenitor or its surrounding material \citep{Ando2005,Murase2006,Senno2018,Chang2024}.
Stripped-envelope supernovae are particularly relevant because they comprise a heterogeneous family spanning SNe~IIb, Ib, and Ic, broad-lined SNe~Ic, interaction-dominated events, and hydrogen-poor superluminous explosions, while the association between SN~1998bw and GRB~980425 established a direct connection between at least some SNe~Ic BL and relativistic explosions \citep{Galama1998,Filippenko1997,Smartt2009,Smith2014,Modjaz2016}.
The circumstellar, shock, and engine conditions relevant to neutrino production may therefore vary substantially both within and across conventional spectroscopic subtypes.

This physical motivation has led to several searches for high-energy neutrinos from supernovae.
The IceCube Collaboration searched more than 1000 core-collapse supernovae, including a stripped-envelope sample, using both individual-source and stacking analyses and found no significant spatial or temporal correlation \citep{Abbasi2023SN}.
Targeted analyses of SNe~Ib/c have also tested choked jet scenarios with unbinned IceCube likelihoods and more realistic jet models, again without a significant correlation \citep{Chang2024}.
For interaction-powered supernovae, particularly hydrogen-rich events with dense circumstellar material (CSM), optical light curves have been used to infer source properties and construct source-specific neutrino expectations, motivating optically informed searches of ZTF transients \citep{Pitik2023,Lincetto2023}. Their quantitative predictions do not transfer directly to hydrogen-poor explosions.
These studies place important limits on the average or model-weighted neutrino output of predefined source populations.
They also share an unavoidable assumption: the population to be combined, and in some cases its relative source weights, must be specified before the neutrino evidence is accumulated.

That assumption is not trivial for stripped-envelope supernovae.
Their conventional taxonomy is based primarily on the presence or absence of hydrogen and helium features and, for SNe~Ic BL, on unusually broad spectral lines \citep{Filippenko1997,Modjaz2014,Liu2016,Modjaz2016,PrenticeMazzali2017}.
Large photometric and spectroscopic samples show systematic differences among the subtypes, but also substantial overlap in luminosity, light curve width, line properties, inferred ejecta mass, and explosion energy \citep{Lyman2016,Prentice2016,Taddia2018}.
In particular, stripped-envelope subtypes are not cleanly separated by peak luminosity and light curve timescale alone, and physically related explosions can cross the traditional spectroscopic boundaries \citep{Lyman2016,PrenticeMazzali2017}.
A spectroscopic class is therefore a physically meaningful population hypothesis, but it need not be the unique partition that best traces the conditions responsible for high-energy neutrino production.
If neutrino-bright explosions occupy only a subset of several conventional classes, stacking the full classes can dilute the signal.

A continuous optical light curve space provides a complementary way to test this possibility without defining a new set of discrete transient classes.
Peak brightness and characteristic rise and decline timescales are simple, interpretable quantities that can be summarized consistently for large survey samples and that encode broad differences in radiated output and temporal evolution \citep{Prentice2016,Taddia2018,Perley2020}.
They are not expected to determine the neutrino output uniquely.
Peak luminosity reflects energy deposition, while rise and decline times depend on photon diffusion and the duration of the power source. For shock-powered events these quantities can therefore carry indirect information about shock power and circumstellar structure.
For hydrogen-rich interacting supernovae, \citet{Pitik2023} showed that high optical luminosity and suitable rise times can accompany efficient neutrino production, but that optically similar events can correspond to different ejecta and circumstellar configurations and to expected IceCube event counts differing by up to approximately two orders of magnitude. The density profile and radial extent also affect neutrino emission from low-mass CSM, as illustrated by the modeling of SN~2023ixf by \citet{Cosentino2025}.
This degeneracy makes the empirical question meaningful: simple optical morphology may still identify a neutrino-bright subset, or the relevant physical variables may lie largely outside that space.
More flexible low-dimensional representations of transient light curves have already proved useful for photometric classification and population studies \citep{Villar2020,Boone2021}. Here we use a smaller, directly interpretable representation and construct it without reference to the IceCube observations.

Here we test whether a neutrino-emitting subset can be missed when stripped-envelope supernovae are grouped only by spectroscopic class.
We use the ZTF Bright Transient Survey to define a three-dimensional optical representation from peak absolute magnitude, half-rise time, and half-fade time \citep{Bellm2019,Graham2019,Perley2020}.
The representation is fitted and frozen using optical data alone, without using IceCube events, source likelihoods, or association probabilities to select the variables or optimize their geometry, and we do not divide it into new transient classes.
We then project the 241 stripped-envelope and related hydrogen-poor transients that overlap the IceCube observing period into this space and attach a time-dependent likelihood from the public 14-year IceTracks-DR2 data to each source \citep{Abbasi2026DR2}.
We test the same source-level evidence in three ways: for a localized enhancement in optical space, for a smooth trend across the space, and for an enhancement aligned with the existing spectroscopic subtypes.
Joint detector-level background realizations preserve correlations among source likelihoods, while score space injections measure how strongly each test responds to the population geometry it was designed to find. We complement this comparison with event-level injections and a physically weighted likelihood stack to quantify the scale of neutrino emission that the sample can probe.

The paper is organized as follows.
Section~\ref{sec:methods} describes the optical sample, the frozen light curve representation, the IceCube likelihood analysis, the population statistics, and the background and injection procedures.
Section~\ref{sec:results} presents the optical population diagnostics, the sensitivity of the complementary population tests, and the neutrino search results.
Section~\ref{sec:discussion} discusses the physical interpretation, detector and selection effects, and implications for future multimessenger population searches.
Section~\ref{sec:conclusion} summarizes the main conclusions.

\section{Data and Methods}
\label{sec:methods}

\subsection{Optical transient sample}
\label{sec:optical_sample}

The Zwicky Transient Facility Bright Transient Survey (BTS) is an untargeted, magnitude-limited spectroscopic survey designed to classify bright extragalactic transients discovered by ZTF with high completeness \citep{Bellm2019,Graham2019,Fremling2020,Perley2020}.
We use the BTS as the parent optical sample because it provides a large spectroscopically classified transient population with comparatively well understood selection properties and uniformly defined light curve measurements.

Our primary science sample is restricted to stripped-envelope supernovae and closely related hydrogen-poor or interaction-dominated massive-star transients.
We include securely classified SNe~IIb, Ib, Ic, Ic BL (Ic-BL in the catalogue and figures), Ibn, Icn, and SLSNe-I, and exclude objects with uncertain primary classifications.
This selection is physically motivated by the high-energy neutrino scenarios considered in this work.
Ordinary stripped-envelope supernovae provide the dominant population, SNe~Ic BL probe explosions connected to relativistic outflows, SNe~Ibn and Icn extend the sample toward strong circumstellar interaction, and SLSNe-I sample the more extreme hydrogen-poor explosion population in which central engine activity may be relevant.

We do not include thermonuclear Type~Ia supernovae in the primary search because their progenitors and explosion mechanisms are qualitatively different from the massive-star core-collapse channels considered here.
A sky/time-matched Type~Ia sample is instead used as an independent negative control in the robustness analysis.
We likewise do not extend the primary sample to the full hydrogen-rich core-collapse population.
Type~II supernovae and strongly hydrogen-rich interacting events occupy substantially different light curve regimes, including recombination-dominated plateaus and extended-envelope evolution, and their inclusion would broaden the scientific question beyond whether a hidden neutrino-emitting population exists within the stripped-envelope family.

The analysis starts from a frozen BTS Sample Explorer CSV export with a P48-detected peak-magnitude cut of $m_{\rm peak}\leq19$ mag. The custom frozen query required pre/post peak coverage, passage of the BTS 2020B alert-filter criterion, uncontaminated reference images, a peak after 2018 May 1, low Galactic extinction ($A_V<1$ mag), and an SN-like light curve; it did not require the BTS ``good visibility'' flag or a galaxy cross-match. We then retain the secure target classifications listed above and apply the parameter-specific requirement that the three optical coordinates be finite and uncensored. The frozen input distributed with the analysis, rather than the evolving live BTS database, defines the analysis sample.

The optical representation uses three uniformly catalogue-defined BTS quantities: peak absolute magnitude, the interval from the pre-maximum half-peak flux to the catalogue optical peak, and the interval from the peak to the subsequent half-peak flux.
We denote the latter two quantities \(t_{1/2,\mathrm{rise}}\) and \(t_{1/2,\mathrm{fade}}\), respectively.
The BTS catalogue peak is tied to the brightest reported P48 detection and can therefore be measured in either the ZTF \(g\) or \(r\) band. The catalogue absolute magnitude is evaluated at this observed peak from the reported redshift and Galactic extinction with the BTS basic $k$-correction; we apply no additional uniform host-extinction correction. The half-maximum times are catalogue interpolation-based measurements that can use prediscovery limits. We retain only uncensored values of both timescales. These quantities are therefore treated as reproducible survey-level morphology coordinates rather than precision measurements of a unique bolometric peak, intrinsic luminosity, or physical diffusion timescale.
The frozen primary representation uses these catalogue timescales in the observer frame, as supplied by the BTS, rather than applying an object-by-object \((1+z)\) correction.
Refitting the optical representation with both timescales divided by $(1+z)$ gives absolute coordinate correlations of 0.9974 and 0.9934 for PC1 and PC2, with a mean ten-neighbor overlap of 0.828 in the neutrino sample (Appendix~\ref{app:pca_stability}). Host extinction remains an uncorrected source of scatter in peak magnitude; this test addresses time dilation, not dust or bandpass systematics.

We require a finite and uncensored peak absolute magnitude and finite, positive, and uncensored measurements of both half-maximum timescales.
The resulting optical reference sample contains 384 transients, of which 316 have an \(r\)-band catalogue peak and 68 a \(g\)-band peak.
Of these, 241 have optical peak epochs within the temporal coverage of IceTracks-DR2 and enter the neutrino analysis; 202 have \(r\)-band and 39 have \(g\)-band catalogue peaks.
The IceCube search sample contains 40 SNe~IIb, 61 SNe~Ib, 66 SNe~Ic, 34 SNe~Ic BL, 11 SNe~Ibn, 2 SNe~Icn, and 27 SLSNe-I.

\subsection{Frozen optical light curve representation}
\label{sec:optical_representation}

For each transient in the optical reference sample, we define the three-dimensional optical vector
\begin{equation}
\mathbf{x}
=
\left(
M_{\rm peak},
\log_{10} t_{1/2,\mathrm{rise}},
\log_{10} t_{1/2,\mathrm{fade}}
\right).
\end{equation}
The logarithm of each positive timescale compresses its dynamic range and makes the representation more sensitive to relative rather than absolute differences in light curve duration.
Each of the three variables is standardized to zero mean and unit variance over the 384-object optical reference sample.

We then apply principal component analysis (PCA), a linear transformation that rotates the standardized variables onto orthogonal directions ordered by the variance they explain \citep{Pearson1901,JolliffeCadima2016}.
With only three input variables, PCA is used here as a transparent coordinate transformation and modest dimensional reduction rather than as a nonlinear or supervised representation-learning method.
The standardization and PCA transformations are fitted once to the complete 384-object optical reference sample and frozen before the neutrino analysis.
The 241 transients entering the IceCube search are subsequently projected through these fixed transformations without refitting.
Using the full optical reference sample, rather than only the IceCube-overlap subset, ensures that the temporal coverage of IceTracks-DR2 does not participate in defining the optical geometry.

The explained-variance fractions of the three principal components are
\begin{equation}
\left(f_{\rm PC1},f_{\rm PC2},f_{\rm PC3}\right)
=
(0.618,\,0.218,\,0.164),
\end{equation}
so that
\begin{equation}
f_{\rm PC1}+f_{\rm PC2}=0.836.
\end{equation}
Thus PC1 and PC2 together retain 83.6\% of the standardized optical variance.
The primary population search therefore uses the PC1--PC2 plane as a simple two-dimensional neighborhood geometry.
We do not assume that the remaining 16.4\% carried by PC3 is physically irrelevant; the full PC1--PC2--PC3 representation is retained as a predefined robustness test. Because PCA is an orthogonal rotation of the standardized three-variable input, Euclidean distance in the full three-component space is exactly equivalent to Euclidean distance in the original standardized variables; only the primary restriction to PC1--PC2 performs dimensional reduction.
The PCA component coefficient vectors are reported in Appendix~\ref{app:pca}.
Their overall signs are conventional and have no physical meaning.
Nearest-neighbor distances are Euclidean distances in the frozen, unwhitened PC score coordinates; no additional metric learning or distance weighting is applied.

Spectroscopic subtype, redshift as an independent feature, apparent peak magnitude, sky position, IceCube exposure, and all IceCube likelihood or association information are excluded from fitting the representation.
The PCA therefore defines a continuous coordinate system for the observed optical population without reference to the IceCube observations.
We do not cluster this space into new transient classes, and no part of the representation is selected or optimized using the IceCube data.

\subsection{Optical-only taxonomy and selection diagnostics}
\label{sec:optical_diagnostics}

Before attaching the source-level neutrino likelihoods, we characterize how the existing spectroscopic taxonomy is represented in the frozen optical space.
Our primary taxonomy diagnostic uses the 316 ordinary SNe~IIb, Ib, Ic, and Ic BL, which form the conventional stripped-envelope sequence while avoiding the more photometrically distinctive Ibn and SLSN-I populations.
As a secondary comparison, we repeat the analysis for the six well-populated classes IIb, Ib, Ic, Ic BL, Ibn, and SLSN-I (\(N=382\)).
The two SNe~Icn are omitted from class-level diagnostics because the sample is too small for a meaningful population statistic.

We first calculate the silhouette coefficient \citep{Rousseeuw1987} using the spectroscopic subtypes as fixed labels in both the PC1--PC2 and PC1--PC2--PC3 representations.
The silhouette coefficient measures global class separation, with values near unity indicating compact and well-separated classes, values near zero indicating substantial overlap, and negative values indicating that many objects lie closer to another class than to their own.

Global separation and local coherence need not be equivalent.
We therefore also define a local subtype-purity statistic using a fixed ten-neighbor scale, matching the neighborhood size adopted later for the primary optical space neutrino statistic.
For each transient, we calculate the fraction of its ten nearest neighbors in PC1--PC2 that share its spectroscopic subtype and average this fraction over the sample.
We compare the observed mean purity with 10,000 random permutations of the subtype labels while keeping the optical coordinates fixed.
This test asks whether spectroscopic labels retain local information in optical space even when they do not form well-separated global clusters.

The choice \(k=10\) was fixed before examination of the real neutrino result.
It remains local, corresponding to only \(10/241 \simeq 4.1\%\) of the IceCube search sample, while averaging over enough sources to avoid a statistic dominated by one or two individual objects.
The same neighborhood size is used consistently in the optical taxonomy diagnostic and the primary neutrino statistic.
Alternative fixed scales \(k=5\), 15, and 20 are retained as predefined robustness tests rather than used to optimize the observed signal.

Finally, because the BTS is magnitude limited, we characterize possible survey-selection and detector-coordinate structure in the 241-object IceCube search sample.
We calculate Spearman rank correlations between PC1--PC3 and redshift, apparent peak magnitude, declination, and optical peak epoch.
Redshift and apparent magnitude probe distance- and flux-selection structure, whereas declination and peak epoch probe the principal sky- and time-dependent coordinates relevant to the IceCube analysis.
These correlations are descriptive only.
They are not used to residualize or redefine the frozen optical representation.

None of the optical-only diagnostics in this section is used to alter the input variables, PCA transformation, neighborhood size, or neutrino population statistics, and they introduce no additional trials into the neutrino significance calculation.

\subsection{IceCube data and source likelihood}
\label{sec:icecube}

We use the public IceCube Second Track Data Release (IceTracks-DR2), which covers 14 years of muon-track data from April 2008 to May 2022 \citep{Abbasi2026DR2}.
The calculation uses the IceTracks-DR2 version~2.0 dataset and detector-response definition implemented in SkyLLH v26.1.0 \citep{Kontrimas2022,Bellenghi2024}.
Because the BTS sample lies within the IC86 era, the source likelihood uses the combined IC86\_I--XI dataset.
Before evaluating the supernova population, we validated the local installation against the public TXS~0506+056 time-dependent benchmark.
Our implementation gives ${\rm TS}=15.440$, $\hat\mu=56966.1$~MJD, $\hat\sigma=28.34$~d, $\hat n_s=7.14$, and $\hat\gamma=2.22$, consistent with the released tutorial value ${\rm TS}=15.480$ and its fitted parameters.

For a transient $j$, the likelihood has the standard signal-background mixture form
\begin{equation}
\mathcal{L}(n_s,\gamma)=\prod_i\left[\frac{n_s}{N}S_{ij}(\gamma)+\left(1-\frac{n_s}{N}\right)B_i\right],
\end{equation}
where $N$ is the number of neutrino events in the selected detector sample.
The signal density combines spatial, energy, and temporal information,
\begin{equation}
S_{ij}=S^{\rm space}_{ij}S^{\rm energy}_{ij}S^{\rm time}_{ij}.
\end{equation}
The spatial term uses the reconstructed event direction and angular uncertainty, while the energy term compares the event energy information with the expectation for a power-law astrophysical source and the detector background.
The primary analysis constrains the fitted signal strength to $n_s\geq0$ and profiles the source spectral index over $1\leq\gamma\leq4$.
For each fixed temporal model, the source test statistic is the log-likelihood ratio
\begin{equation}
{\rm TS}=2\ln\frac{\mathcal{L}(\hat n_s,\hat\gamma)}{\mathcal{L}(n_s=0)}.
\end{equation}

The temporal signal probability density is Gaussian and centered on the observed BTS optical peak,
\begin{equation}
S^{\rm time}_{ij}\propto\exp\left[-\frac{(t_i-t_{{\rm peak},j})^2}{2\sigma_t^2}\right].
\end{equation}
We use the catalogue optical peak because it provides a uniformly defined directly observed reference epoch for the full BTS sample, whereas explosion epochs are not constrained uniformly. The peak band itself is not required to be identical across objects, which is why an $r$-band-only branch is retained as a robustness test.
The frozen primary temporal bank uses observer-frame Gaussian widths $\sigma_t=10$, 30, and 100~d, spanning prompt to more extended emission around optical maximum without selecting a unique physical emission model.
For source $j$ we define
\begin{equation}
q_j=\max\left({\rm TS}_{10},{\rm TS}_{30},{\rm TS}_{100}\right).
\end{equation}
The identical maximum-over-three procedure is repeated in every calibration and global-background realization, so the temporal-scale trial is included empirically.
A 300-day scale is considered only as a robustness branch (Section~\ref{sec:robustness_methods}).

\subsection{Source-specific calibration}
\label{sec:calibration}

Raw source statistics are not directly comparable because IceCube background and sensitivity vary with source direction, epoch, and detector response.
We therefore transform each source statistic to an empirical source-specific probability using an independent calibration ensemble,
\begin{equation}
p_j=\frac{1+\#\{q_{bj}^{\rm cal}\geq q_j^{\rm obs}\}}{B_{\rm cal}+1},
\end{equation}
where the $+1$ Monte Carlo correction prevents zero tail probabilities \citep{PhipsonSmyth2010}.
Before the inverse-normal transform, probabilities are clipped to the finite-simulation interval
\begin{equation}
\frac{0.5}{B_{\rm cal}+1}\leq p_j\leq1-\frac{0.5}{B_{\rm cal}+1},
\end{equation}
which prevents infinite endpoint scores without changing the ordering of the source evidence.
We then define
\begin{equation}
z_j=\Phi^{-1}(1-p_j),
\end{equation}
where $\Phi$ is the standard-normal cumulative distribution function.
Thus $p_j=0.5$ corresponds to $z_j=0$, positive values indicate more signal-like-than-median source statistics, and negative values indicate below-median statistics. The inverse-normal mapping was fixed before unblinding because, for an ideal continuous uniform-$p$ null, it produces unit-normal marks and gives equal-weight sums a natural reference scale.
The $z_j$ values are common monotonic calibrated evidence marks; they are not treated as independent Gaussian significances in the real analysis.
In particular, because the fitted signal strength is constrained to be non-negative, source-level background test statistics can have a boundary-induced point mass at the null value and many tied realizations.
The empirical $p_j$ values, and therefore the joint-null distribution of $z_j$, need not be exactly continuous, standard normal, or centered at zero.
This is why a negative raw subtype sum is not by itself evidence for a physical deficit; all population inferences below are calibrated against the empirical joint background.
The publication analysis uses $B_{\rm cal}=2000$ calibration trials.
We retain the numerical likelihood output at full precision in the rank transformation, including residual negative values of order $10^{-16}$ arising at the fit boundary. The inclusive tail convention treats exact ties conservatively. The empirical null is generated with the same transformation, and we quantify the boundary mass and clipping below.

The source-specific transform calibrates marginal background behavior, not physical signal sensitivity.
Source positions, peak epochs, distances, and optical coordinates remain fixed in the population analysis, and the same source-specific transform is applied to the independent global-background ensemble described below.
This procedure makes the interpretation of background evidence comparable across sources while leaving the expected distance and declination dependence of a physical neutrino signal intact.

\subsection{Three complementary population statistics}
\label{sec:populationtests}

The same calibrated source scores are used to test three distinct organizations of a possible neutrino-emitting population.
No distance, optical-luminosity, or model-based source weight is introduced in these population statistics. This choice is deliberate: the primary question is whether background-calibrated neutrino evidence is organized in the optical representation, not whether the sources follow a specified standard-candle or distance-weighted neutrino-emission model. A distance-weighted stack would test a different physical hypothesis and, in this magnitude-limited sample, would also couple directly to the redshift structure already present in the optical coordinates.

For the localized optical space test, we identify the $k=10$ nearest \emph{other} objects to each transient by Euclidean distance in the frozen, unwhitened PC1--PC2 score plane. Because PCA is an orthogonal rotation of the standardized inputs, this unwhitened metric is the Euclidean metric of the standardized three-variable space after projection onto the first two principal directions; whitening would impose an additional variance reweighting rather than simply changing coordinates.
The center object's own neutrino score is excluded, so the statistic measures evidence in the surrounding optical neighborhood rather than automatically rewarding a source for serving as its own center. Individual high-scoring sources can still contribute as neighbors to nearby centers; their repeated participation in overlapping neighborhoods is preserved and calibrated by the joint global background.
For a center $i$ we define
\begin{equation}
S_i=\frac{1}{\sqrt{k}}\sum_{j\in\mathcal{N}_{k}(i)}z_j,\qquad k=10,
\end{equation}
and the primary global statistic is
\begin{equation}
\Tlocal=\max_i S_i.
\end{equation}
The factor $1/\sqrt{k}$ is the natural normalization for a sum of independent unit-variance marks; departures from that idealization, including cross-source covariance, are calibrated with the joint detector background rather than assumed analytically.
The maximization over all possible neighborhood centers is repeated in every global-background realization and is therefore included in the final trial correction.

To test for a smooth dependence across the optical representation, let $X$ be the $N\times2$ matrix of centered and standardized PC1--PC2 source coordinates.
We form the thin QR decomposition $X=QR$, so that the two columns of $Q$ provide an orthonormal basis for the linear optical-coordinate subspace. This standardization is separate from the unwhitened metric used for nearest-neighbor geometry. Because $\Tgrad$ depends only on the projection norm onto the two-dimensional column space, nonzero rescaling of either PC column before QR does not change the statistic.
The continuous statistic is
\begin{equation}
\Tgrad=\left\|Q^{\rm T}\mathbf{z}\right\|^2.
\end{equation}
This statistic measures the squared projection of the neutrino-evidence vector onto a linear trend across the dominant optical directions and is sensitive to either sign or orientation of that trend. Because the optical-coordinate columns are centered before the QR decomposition, the constant vector is not part of this subspace: $T_{\rm grad}$ therefore tests morphology-dependent variation rather than a source-independent common offset in all calibrated scores.
Its significance is determined empirically from the joint background rather than from a Gaussian regression approximation.

For spectroscopic subtype $C$, containing $N_C$ transients, we define
\begin{equation}
S_C=\frac{1}{\sqrt{N_C}}\sum_{i\in C}z_i,
\end{equation}
and
\begin{equation}
\Tsubtype=\max_C S_C.
\end{equation}
The predefined maximum includes IIb ($N=40$), Ib ($N=61$), Ic ($N=66$), Ic BL ($N=34$), Ibn ($N=11$), and SLSN-I ($N=27$).
The two-object Icn sample is reported descriptively but is not included in the maximum-over-subtypes statistic.
The $1/\sqrt{N_C}$ factor prevents a raw sum from being dominated solely by subtype sample size in the ideal unit-variance limit; the actual correlated background is again calibrated empirically.

The three raw statistics are not on a common numerical scale and are not compared directly.
Each is evaluated through its own joint-background probability and through injections matched to different source-population geometries.
The three hypotheses were specified separately rather than combined into an omnibus statistic, so the quoted $p$-values are test-specific global probabilities: each includes the internal look-elsewhere structure of that statistic, but no additional minimum-$p$ selection is performed across the three reported hypotheses. In particular, $p_{\rm local}$ below denotes the global probability of the localized population statistic after maximization over all neighborhood centers; it is not a single-source ``local $p$-value.''
We do not partition the optical space into new transient classes: each supernova retains its continuous optical coordinates, and the tests ask whether the independently calibrated neutrino evidence is locally concentrated, smoothly varying, or aligned with the existing spectroscopic taxonomy.

\subsection{Joint detector-level global null}
\label{sec:jointnull}

Source-specific calibration equalizes the marginal interpretation of each score but does not make the source scores independent.
Different supernovae can share IceCube events, have overlapping temporal windows, and sample correlated sky- and time-dependent detector structure.
A simple permutation of the calibrated $z_j$ values would therefore not reproduce the relevant population null.

We instead calibrate each source marginally but test the population jointly.
For every global trial, the standard SkyLLH background-trial machinery for the IceTracks-DR2 dataset generates one shared zero-signal detector pseudo-data realization.
That single realization---rather than independently resampled source scores---is analyzed against all 241 fixed source positions and peak epochs, producing a joint vector of source statistics.
The vector is transformed using the independent frozen source-specific calibration ensemble, after which the complete population statistic, including the maximum over neighborhood centers or subtypes where appropriate, is recomputed.
The optical coordinates, spectroscopic labels, source positions, and source epochs remain fixed.
Thus any correlations caused by shared neutrino events, overlapping time windows, or detector-dependent background structure are carried coherently through a trial.
The SkyLLH version, dataset definition, trial configuration, and random-seed schedule are recorded in the public analysis repository; the analysis does not rely on a permutation of already-calibrated source scores.
This construction preserves the cross-source covariance and look-elsewhere structure relevant to the observed source set.

For an observed statistic $T_{\rm obs}$, the global probability is
\begin{equation}
p_{\rm global}=\frac{1+\#\{T^{(b)}\geq T_{\rm obs}\}}{B_{\rm global}+1}.
\label{eq:global_p}
\end{equation}
The publication analysis uses $B_{\rm global}=10000$ global trials, independent of the $B_{\rm cal}=2000$ source-calibration trials, giving a minimum Monte Carlo probability of order $10^{-4}$. For a probability near 0.5 the binomial Monte Carlo standard error from 10,000 global trials is about 0.005 (and is smaller toward the tails); the primary probabilities are quoted to three decimals for reproducibility rather than as three-digit measurement precision.
The final matrices were assembled by concatenating validated development ensembles of 200 calibration and 500 global trials with independently generated extensions of 1800 and 9500 trials, respectively. The released seed schedule records the exact trial ranges used for both ensembles.
The resulting inference is conditional on the observed BTS source set and frozen source geometry; optical selection and distance structure affect physical sensitivity and generalizability, but not the validity of this conditional empirical null.

\subsection{Power tests and analysis freeze}
\label{sec:power_methods}

Before formal inspection of the complete neutrino result, we performed an idealized injection-and-recovery benchmark in calibrated score space. In this design benchmark the source marks are treated as independent standard-normal variates under the null, $z_i\overset{\rm iid}{\sim}\mathcal{N}(0,1)$; this idealization is used only to compare statistic--signal matching and is not used for the real-data significance.
The optical coordinates and subtype labels of the 241 sources were held fixed, and signal was represented by a common positive shift
\begin{equation}
z_i\rightarrow z_i+\Delta z
\end{equation}
for members of a predefined injected population.
The benchmark used $10^5$ null realizations and $2\times10^4$ injection realizations per scenario at each of $\Delta z=0.5,0.75,1.0,1.25,$ and $1.5$, evaluated at the prespecified common design threshold $\alpha=0.01$. This 1\% level is used to compare sensitivity across statistics and is not an additional post-unblinding selection on the observed data.
The three publication signal organizations were defined as rules on the frozen 241-source representation: (i) a compact injection in optical space in which a center is drawn from the frozen PC1--PC2 graph and the same positive shift is applied to its ten nearest other objects, (ii) a broad population occupying the upper quintile of the frozen PC1 ranking under the frozen component-sign convention, and (iii) all 34 SNe~Ic BL in the IceCube-overlap sample. In the compact scenario the center itself is excluded from the shifted set, exactly as it is excluded from the localized statistic. The center is selected without reference to spectroscopic subtype or neutrino score, so the quoted compact-scenario power is an average over generic local regions of the frozen optical graph rather than the sensitivity to one named or post-selected neighborhood.
The compact benchmark was therefore frozen as a subtype-agnostic local-region rule and was not defined from the observed neutrino scores; it represents a generic compact population in the optical graph rather than a named astrophysical subgroup. The broad-PC1 injection is likewise a specific frozen geometry rather than a sign-invariant physical definition: reversing the arbitrary PCA sign would exchange the upper and lower tails. The gradient statistic itself is sign-invariant, but its quoted power curve is conditional on the frozen upper-tail membership, which is relevant because PC1 is correlated with redshift in the magnitude-limited sample.
The injected $\Delta z$ is a statistical score space effect and is not interpreted as a unique neutrino fluence, luminosity, or emitted energy.

After unblinding, we evaluated the same score space shifts on top of the full joint IceCube background while retaining the predefined scenario rules and matched statistics; no signal organization was redefined from the observed neutrino scores. For each scenario and each grid value $\Delta z=0,0.25,\ldots,3.0$, we draw 20,000 baseline calibrated-score vectors with replacement from the 10,000-trial joint-background ensemble. For the compact scenario, a graph center is then drawn independently for each injected realization and its ten nearest neighbors receive the shift; the broad-PC1 and Ic BL memberships remain fixed by their frozen definitions.
The background ensemble is therefore detector-level, whereas the injected signal remains a calibrated-score perturbation rather than an event-level simulation of astrophysical neutrinos.
This joint-background score-injection calculation quantifies sensitivity to the prescribed score perturbations and allows a direct comparison with the earlier independent-score benchmark. Conditional on the fixed 10,000-trial empirical background library, the 20,000 injection draws at a given grid point have a maximum binomial standard error of about 0.0035 at 50\% power; uncertainty associated with the finite background library itself is not separately propagated. Detection-power and exclusion-scale crossings are obtained by piecewise-linear interpolation between adjacent $\Delta z$ grid points, and are therefore reported to two decimal places rather than as higher-precision sensitivity measurements. The additive shifts need not remain within the finite support of the empirical rank transform.
For a fixed global threshold $T_\alpha$, we define the detection power as
\begin{equation}
\mathcal{P}(\Delta z)=P\!\left(T\geq T_\alpha\mid\Delta z\right),
\end{equation}
and report the score shifts required for 50\%, 80\%, and 90\% power at $\alpha=0.01$.
We additionally define an approximate one-sided 90\% score-shift exclusion scale by inverting the sampling distribution of the observed statistic,
\begin{equation}
P\!\left(T\leq T_{\rm obs}\mid\Delta z_{90}^{\rm excl}\right)=0.1.
\end{equation}
This is a one-sided frequentist inversion within the common additive-score-shift model. It is used as a score space exclusion benchmark rather than as a coverage statement for a physical neutrino parameter, and it is not a neutrino-fluence upper limit.

The optical inputs, standardization and PCA transformation, primary PC1--PC2 geometry, $k=10$ neighborhood scale, 10/30/100-day temporal bank, three population statistics, and injected population organizations were frozen before formal inspection of the complete neutrino result.
Post-unblinding analyses characterize the sensitivity of the frozen search and include separate detector-level injection and stacking benchmarks described below; the primary statistics and their calibration are unchanged.

\subsection{\texorpdfstring{Physical signal injections and likelihood stacking}{Physical signal injections and likelihood stacking}}
\label{sec:physical_methods}

We simulate neutrino events to estimate the sensitivity of the search to a given emitted energy. Let $\mathcal{E}_{\nu}$ denote the isotropic-equivalent energy in the muon-neutrino and antineutrino component (after flavor conversion), expressed in the source frame. For a power-law emission spectrum $dN_\nu/dE_s=C E_s^{-\gamma}$ between $E_{s,\min}$ and $E_{s,\max}$, the normalization and observer-frame differential number fluence are
\begin{equation}
{\mathcal{E}_{\nu}=C\int_{E_{s,\min}}^{E_{s,\max}}E_s^{1-\gamma}\,dE_s,}
\end{equation}
\begin{equation}
{\frac{d\mathcal{F}_{\nu,j}}{dE}=\frac{C(1+z_j)^{3-\gamma}}{4\pi D_{L,j}^2}E^{-\gamma},}
\end{equation}
where $E$ is the observer-frame neutrino energy, $z_j$ here denotes cosmological redshift, and $D_{L,j}$ is the luminosity distance calculated in a flat $\Lambda$CDM cosmology with $H_0=70$ km s$^{-1}$ Mpc$^{-1}$ and $\Omega_m=0.3$. The fluence vanishes outside the redshifted emission band. The expected number of detected tracks from source $j$ is
\begin{equation}
{\mu_j=f_{{\rm live},j}\int A_{\rm eff}(E,\delta_j)\frac{d\mathcal{F}_{\nu,j}}{dE}\,dE,}
\label{eq:mu_physical}
\end{equation}
with $A_{\rm eff}$ the public IC86 effective area and $f_{{\rm live},j}$ the integral of the normalized emission time profile over the published detector uptime. We adopt a Gaussian centered on the optical peak with an observer-frame standard deviation of 30 days as the reference emission model. For each source we draw an independent Poisson number of events with mean $\mu_j$, sample the true energy from the effective-area-weighted fluence, and sample arrival times conditional on detector uptime. Reconstructed energy, angular separation from the source, and angular uncertainty are jointly sampled from the public IC86 smearing matrix, using uniform sampling within the tabulated bins and a uniform azimuth about the source direction. The simulated events are appended to a single shared scrambled detector realization. Thus the physical signal is sparse at low fluences, and the distribution of signal events over the optical graph depends on distance and detector response. The primary injection spectrum is $\gamma=2$ over 1--100 TeV in the source frame; we also evaluate expected counts for $\gamma=2.5$ and for a broader emission band.

For comparison with the mark-based search we form an event-level stacked likelihood. With normalized weights $w_j$ and source signal densities $S_{ij}$, the common mixture ratio is $R_i=\sum_jw_jS_{ij}/B_i$ and the test statistic is
\begin{equation}
{T_{\rm stack}=2\max_{n_s\geq0}\sum_{i=1}^{N}\ln\left[1+\frac{n_s}{N}(R_i-1)\right].}
\end{equation}
We use a common signal fraction for the entire event sample rather than multiply likelihoods of individual sources, which could count the same event more than once. The stack uses a fixed $\gamma=2$ energy PDF from the source likelihood and a peak-centered 30-day Gaussian. The finite true-energy band is imposed on the injected spectrum, not as an additional event selection in the likelihood. We consider three weight prescriptions, each normalized to unit sum: equal expected track contributions ($w_j\propto1$), the standard-candle response ($w_j\propto\mu_j$), and a comparison in which the geometric distance factor is removed ($w_j\propto\mu_j D_{L,j}^2$). The last retains redshift-dependent spectral effects and is not exactly a common-fluence model. Each stack is calibrated with 800 independent shared-background trials; its upper-tail probability uses the same rank convention as Equation~\ref{eq:global_p}. The three original population statistics are evaluated from the unchanged source likelihood bank and calibrated using the 9900 global trials remaining after reserving 100 seeds for the exploratory injections. All comparisons below use test-specific probabilities, not a minimum-p selection.

To examine the effect of population membership separately from total detected signal strength, we use 12 paired background realizations and compare emission from all 241 sources, a uniformly drawn subset of 60 sources, and the lowest and highest 60 sources ranked by PC1 under the frozen sign convention. Within each emitting set we assign equal intrinsic energy, rescaled to give the same total expectation of 31.69 detected tracks; the full catalogue remains in all six searches. The random subset is drawn independently for each realization. These are conditional power experiments rather than models of the intrinsic luminosity function.

A separate timing experiment reuses the 24 matched high-energy realizations and resamples only the signal arrival times, conditional on uptime. The alternatives are Gaussians centered 30 days before peak with width 5 days, and 60 days after peak with width 30 days, all in the observer frame. The source identities, actual detected counts, true and reconstructed energies, directions and angular uncertainties remain fixed; detector azimuth is updated for the new times. Thus the experiment isolates timing at fixed detected events, rather than fixing the intrinsic emission energy for the alternative profiles. The likelihood templates and all background thresholds are unchanged. The half-rise time is not an explosion-time estimator: it spans only the interval from half-maximum to peak. We therefore quantify the effect of a lag by injections rather than introduce an explosion-epoch or lag scan into the frozen search.

The energy dependence of the matched physical stack is then evaluated on a separate ensemble of 100 background and signal realizations at each of six fixed energies, from $10^{49}$ to $5\times10^{49}$ erg per source. The seeds are disjoint from the stacked-null calibration and exploratory injections. Within each seed, larger energies are generated by adding independent Poisson increments, preserving the marginal signal distribution at each energy. For a tested energy $\mathcal{E}_{\nu}$, we invert a lower-tail Monte Carlo test with the observed stacked statistic as the reference:
\begin{equation}
{p_{\mathcal{E}_{\nu}}=\frac{1+\#\{T_b(\mathcal{E}_{\nu})\leq T_{\rm obs}\}}{101}.}
\label{eq:energy_inversion}
\end{equation}
The inclusion of ties is essential because the non-negative signal-strength fit produces a point mass at zero. Energies with $p_{\mathcal{E}_{\nu}}\leq0.1$ are excluded at the nominal 90\% level under the simulated model. This inversion is evaluated only at the sampled energy points. It does not provide a continuous confidence bound without additional assumptions. The physical response and the tests are conditional on the public detector response, the adopted distances, the additive injection model, and the scrambled-background construction; detector and distance systematic uncertainties are not propagated.

\subsection{Robustness tests and negative control}
\label{sec:robustness_methods}

The primary analysis choices are not retuned after unblinding.
Instead, we use a set of robustness branches to test distinct sources of methodological sensitivity while retaining the frozen source-level likelihood and population search framework.
The complete numerical results are reported in Appendix~\ref{app:robustness}.

We first test the dependence on optical geometry.
The localized search is repeated with fixed neighborhood sizes $k=5$, 15, and 20 in addition to the primary $k=10$ choice, as described in Appendix~\ref{app:k_robustness}.
We also repeat the search in the full PC1--PC2--PC3 representation rather than the primary two-dimensional plane.
Because SLSNe-I have the largest influence on the second principal direction in the leave-one-subtype-out optical diagnostic, we additionally repeat the analysis after excluding SLSNe-I while retaining the originally frozen PCA transformation. This branch therefore tests population composition under the frozen representation; it is not a post-unblinding refit of the optical coordinate system. Appendix~\ref{app:pca_stability} quantifies how the optical geometry itself changes in leave-one-subtype-out refits.
These branches test sensitivity to local scale, dimensional projection, and the presence of an optically distinctive transient population without redefining the primary representation after unblinding.

We also recompute all three mark statistics on fixed spectroscopic subsets: IIb/Ib/Ic/Ic BL, IIb/Ib/Ic, Ibn/Icn, the sample excluding SLSNe-I, and SLSNe-I alone. The PCA transformation and source calibration are unchanged; the neighborhoods and centered gradient basis are rebuilt on the surviving sources and the same statistic is evaluated on each of the 10,000 joint-background vectors. These post-unblinding composition diagnostics are not additional discovery tests.

We next test survey- and sample-selection effects.
The search is repeated for a brighter subsample with $m_{\rm peak}\leq18.5$, where the BTS spectroscopic completeness is highest \citep{Perley2020}, and for the subset of events whose reported optical peak is measured in the ZTF $r$ band.
To test sensitivity to the finite end date of IceTracks-DR2, we also impose a 100-day buffer between the supernova peak and the endpoint of the neutrino data.
These tests probe, respectively, the magnitude-limited sample boundary, dependence on photometric peak band, and possible temporal-edge effects. In each deterministic subset branch, the originally frozen scaler/PCA transformation is retained and the localized statistic is recomputed on the surviving source set; these checks therefore alter sample membership without refitting the optical representation.

Independent neutrino-analysis branches test assumptions about the signal model.
We extend the temporal bank by adding a 300-day Gaussian scale and repeat the likelihood calculation with fixed power-law indices $\gamma=2.0$ and $\gamma=2.5$, rather than profiling over $1\leq\gamma\leq4$.
These branches use separately validated ensembles of $B_{\rm cal}=200$ and $B_{\rm global}=500$ and are therefore reported as independent robustness checks rather than combined with the publication 2000/10000 matrices. Their global probabilities have a discrete resolution of $1/501\simeq0.002$ and a binomial Monte Carlo standard error as large as about 0.022 near $p=0.5$, so sub-percent differences among these branches are not physically meaningful.

Finally, we use a sky/time-matched Type~Ia sample as an external negative control.
The control contains 241 ordinary SNe~Ia selected without replacement using a matching cost constructed from declination, optical peak epoch, and $\log_{10}z$.
The two-sample KS distances are 0.025 in declination and 0.029 in peak epoch, but 0.519 in $\log_{10}z$ (median redshift 0.068 versus 0.034). The control checks the likelihood and calibration machinery for a population with similar sky and time coverage; it does not test equal physical sensitivity, control the optical distance-selection gradient, or establish that Type~Ia emission is identically zero.
The Type~Ia objects are projected through the same frozen stripped-envelope standardization and PCA transformations, without fitting an Ia-specific representation, and the $k=10$ localized statistic is then evaluated with its own 200/500 calibration and global-background ensembles.
None of the robustness branches is used to select an alternative primary result. Their probabilities are reported as a complete diagnostic set rather than searched for a minimum $p$ value, and no secondary discovery claim is based on them.

\section{Results}
\label{sec:results}

\subsection{Spectroscopic taxonomy and optical light curve morphology define different population structures}
\label{sec:results_optical}

\begin{figure*}
\centering
\includegraphics[width=\textwidth]{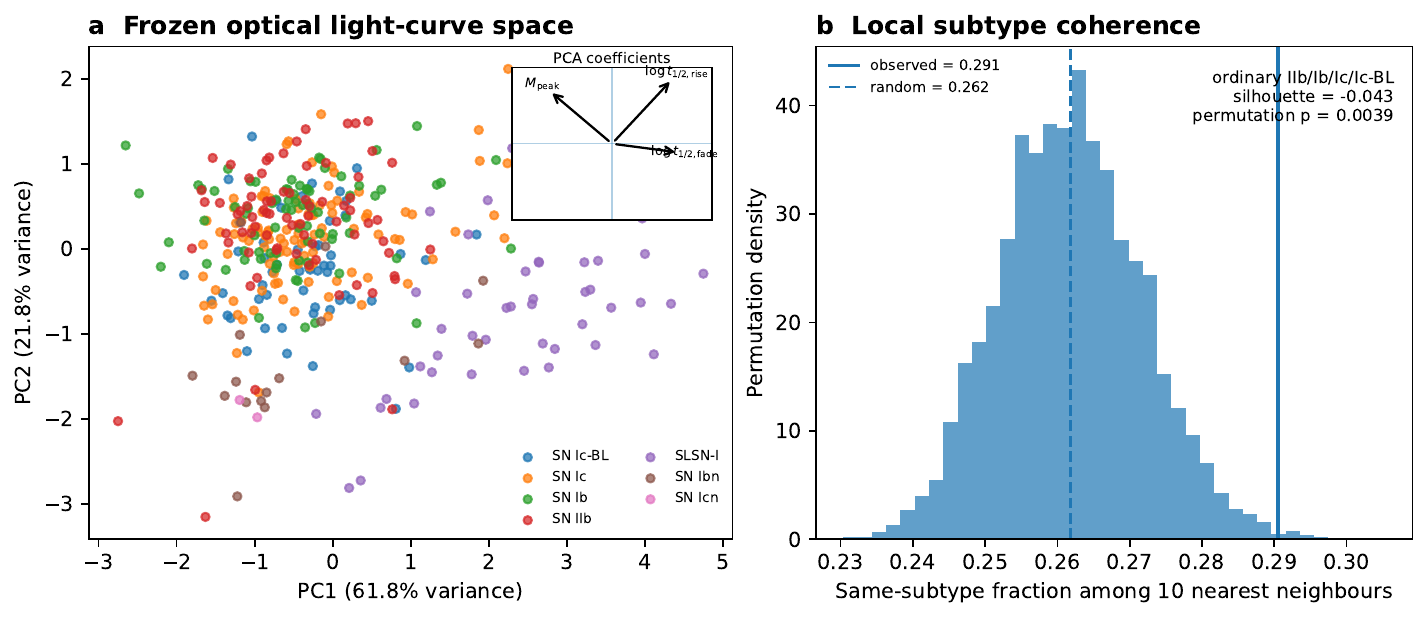}
\caption{\textbf{Spectroscopic taxonomy and first-order optical light curve morphology are related but not equivalent.} \textbf{a}, Frozen PC1--PC2 representation of the 384-object BTS optical reference sample, with the explained variance on each axis and an inset showing the PC1--PC2 coefficient vectors of the three standardized input variables. The arrows originate at $(0,0)$; their overall PCA sign convention is arbitrary. \textbf{b}, Permutation distribution of the ten-neighbor same-subtype purity for ordinary SNe~IIb, Ib, Ic, and Ic BL. The observed purity is 0.291 compared with a random-label expectation of 0.262 ($p=0.0039$), while the global PC1--PC2 silhouette coefficient is $-0.043$. The modest excess in local purity coexists with substantial global overlap.}
\label{fig:optical}
\end{figure*}

The stripped-envelope population occupies a continuous distribution in catalogue peak absolute magnitude and characteristic light curve timescale rather than separating into distinct regions according to spectroscopic subtype.
The first two principal components contain 83.6\% of the standardized optical variance, but SNe~IIb, Ib, Ic, and Ic BL overlap strongly in the frozen PC1--PC2 representation (Figure~\ref{fig:optical}).
The PCA coordinates and ten-neighbor geometry are stable under bootstrap refitting, as quantified in Appendix~\ref{app:pca}.

For the 316 ordinary SNe~IIb, Ib, Ic, and Ic BL, the silhouette coefficients are
\begin{equation}
s_{\rm PC1-PC2}=-0.043,
\qquad
s_{\rm PC1-PC2-PC3}=-0.026.
\end{equation}
Values near or below zero indicate that the spectroscopic labels do not correspond to well-separated global clusters in either the two- or three-dimensional optical representation.

The subtype labels are nevertheless not randomly distributed in optical space.
Using the fixed ten-neighbor scale, the mean fraction of same-subtype neighbors is
\begin{equation}
P_{10}^{\rm obs}=0.291,
\end{equation}
compared with a random-label expectation
\begin{equation}
P_{10}^{\rm perm}=0.262.
\end{equation}
Only 38 of 10,000 subtype-label permutations produce a purity at least as large as the observed value, corresponding to $p=0.0039$.
The excess purity is only 0.029 in absolute terms. The permutation result indicates a modest local association, not a useful separation into classes; the substantial overlap agrees with earlier stripped-envelope light curve studies \citep{Lyman2016,Prentice2016,Taddia2018}.

The same qualitative result is obtained when Ibn and SLSN-I are included.
For the six well-populated classes, the PC1--PC2 silhouette coefficient remains close to zero at $-0.011$, while the ten-neighbor purity increases to 0.330 compared with a random expectation of 0.198. None of the 10,000 shuffled-label realizations reaches the observed value; with the stated $+1$ Monte Carlo correction this corresponds to $p=1/10001\simeq1.0\times10^{-4}$.
The full optical diagnostics are given in Appendix~\ref{app:optical} and Table~\ref{tab:optical_diagnostics}.

This is the reason for carrying both morphology-based and subtype-based neutrino tests forward.
Spectroscopic subtype and first-order optical morphology contain related information, but they do not partition the sample in the same way.
A neutrino-emitting subset could therefore span several conventional subtypes while remaining compact or smoothly varying in optical space.

As expected for a magnitude-limited BTS sample \citep{Perley2020}, the optical representation also contains distance-related selection structure.
Within the 241-object IceCube search sample, the Spearman correlations with redshift are
\begin{equation}
\begin{aligned}
\rho({\rm PC1},z)&=0.590, &
\rho({\rm PC2},z)&=-0.407,\\
\rho({\rm PC3},z)&=-0.270.&&
\end{aligned}
\end{equation}
By contrast, none of the first three principal components correlates appreciably with declination ($|\rho|<0.034$) or optical peak epoch ($|\rho|<0.109$).
The optical coordinates therefore contain a clear distance-selection gradient but do not simply trace the sky- and time-dependent coordinates most directly associated with the IceCube response.
The complete correlation matrix, including apparent peak magnitude, is given in Appendix Table~\ref{tab:corr}.

\subsection{Detection power depends on population organization}
\label{sec:results_power}

\begin{figure*}
\centering
\includegraphics[width=\textwidth]{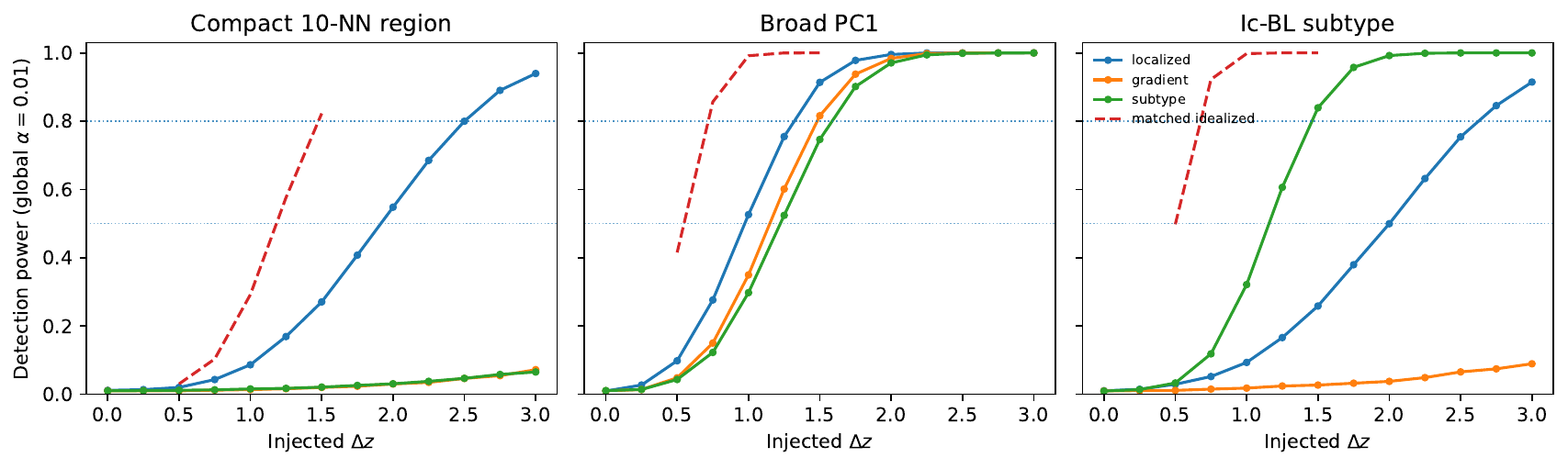}
\caption{\textbf{Detection power depends on how the signal-producing population is organized.} The panels show the random-center compact 10-NN optical space scenario, the frozen upper-PC1-quintile population, and a signal confined to the Ic BL subtype. Solid curves show power measured against the final joint IceCube background for the localized, gradient, and subtype statistics at a global false-positive probability of 1\%. The dashed curve in each panel shows only the matched statistic in the pre-unblinding idealized independent-score benchmark; selected cross-statistic powers from that idealized benchmark are tabulated in Appendix~\ref{app:power}. Horizontal guides mark 50\% and 80\% power. Each power point uses 20,000 injection realizations. Conditional on the fixed empirical background library, the binomial $1\sigma$ sampling uncertainty is at most approximately 0.0035 at 50\% power and is smaller away from the midpoint; finite-background-library uncertainty is not included in that number.}
\label{fig:power}
\end{figure*}

Across the three publication benchmark geometries, the injection experiments demonstrate that no single population statistic is uniformly optimal.
Instead, the most sensitive test depends on how the signal-producing population is organized in the source sample (Figure~\ref{fig:power}).
The explicit cross-statistic comparisons in this subsection are taken from the pre-unblinding idealized independent-score benchmark and are used to establish matched-statistic ordering; they should not be read as the physical sensitivity of the final IceCube search. The corresponding joint-background sensitivity is presented in Section~\ref{sec:results_realism}.

The largest contrast in the idealized benchmark occurs for the compact 10-NN scenario, whose membership is defined from optical proximity without using spectroscopic subtype labels.
At an injected score shift of $\Delta z=1.5$, the localized $k=10$ statistic reaches a detection power of
\begin{equation}
\mathcal{P}_{\rm local}=0.823,
\end{equation}
whereas the maximum-over-subtypes statistic reaches only
\begin{equation}
\mathcal{P}_{\rm subtype}=0.082.
\end{equation}
A population test defined strictly by spectroscopic class can therefore lose substantial sensitivity when the signal-producing subset is organized by optical proximity rather than by those class boundaries.

The converse is true when the injected population is defined by an existing spectroscopic class.
For a signal confined to the Ic BL population with $\Delta z=1.0$, the subtype statistic reaches
\begin{equation}
\mathcal{P}_{\rm subtype}=0.998,
\end{equation}
compared with
\begin{equation}
\mathcal{P}_{\rm local}=0.228
\end{equation}
for the localized optical space statistic.
Thus, when the physical signal population follows the spectroscopic taxonomy, the class-based statistic is the appropriately matched and substantially more powerful test.

A broad enhancement organized along PC1 is instead best matched to the continuous-gradient statistic.
At $\Delta z=0.75$, the gradient statistic reaches a power of 0.857, compared with 0.633 for the localized statistic.
The subtype statistic also retains substantial power, 0.842, consistent with the optical-only result that spectroscopic subtype and optical light curve position are related rather than statistically independent.

The injection study makes a simple methodological point that does not depend on the real-data outcome: the preferred statistic changes with the organization of the signal-producing sources.
The optical space tests are therefore complements to subtype-based searches, not replacements for them.
The selected idealized cross-statistic powers quoted above are listed in Appendix Table~\ref{tab:idealized_crosspower}, and the idealized-to-joint-background sensitivity comparison for the three publication geometries is summarized in Appendix~\ref{app:power}.

\subsection{Realistic IceCube backgrounds reduce score space sensitivity}
\label{sec:results_realism}

The identity of the best-matched statistic is stable between the idealized and joint-background calculations, but the score space sensitivity is not.
The full joint IceCube background requires systematically larger injected score shifts to achieve a given detection probability than the independent-score benchmark (Figure~\ref{fig:power}; Appendix Figure~\ref{fig:realism}).

For the compact 10-NN scenario, the score shift required for 50\% detection power increases from $\Delta z_{50}=1.18$ in the idealized calculation to $\Delta z_{50}=1.91$ with the joint IceCube background.
The corresponding 80\% thresholds increase from 1.48 to 2.50.
For the broad PC1 population, the 50\% threshold increases from 0.55 to 1.15, while for the Ic BL population it increases from 0.50 to 1.16.
Across the power levels reached in both calculations, the realistic joint background therefore requires an injected score shift approximately $1.6$--$2.3$ times larger than the idealized independent-score calculation.

The matched-statistic ordering nevertheless survives this loss of score space sensitivity.
Within the three benchmark geometries, the localized statistic remains best matched to the compact 10-NN scenario, the gradient statistic to the frozen broad-PC1 population, and the subtype statistic to a class-aligned signal.
Idealized score space simulations are useful for comparing tests, but they are optimistic about the score space sensitivity obtained with the correlated, heterogeneous background of the real neutrino data.

\subsection{No localized neutrino structure is detected}
\label{sec:primary}

\begin{figure*}
\centering
\includegraphics[width=0.86\textwidth]{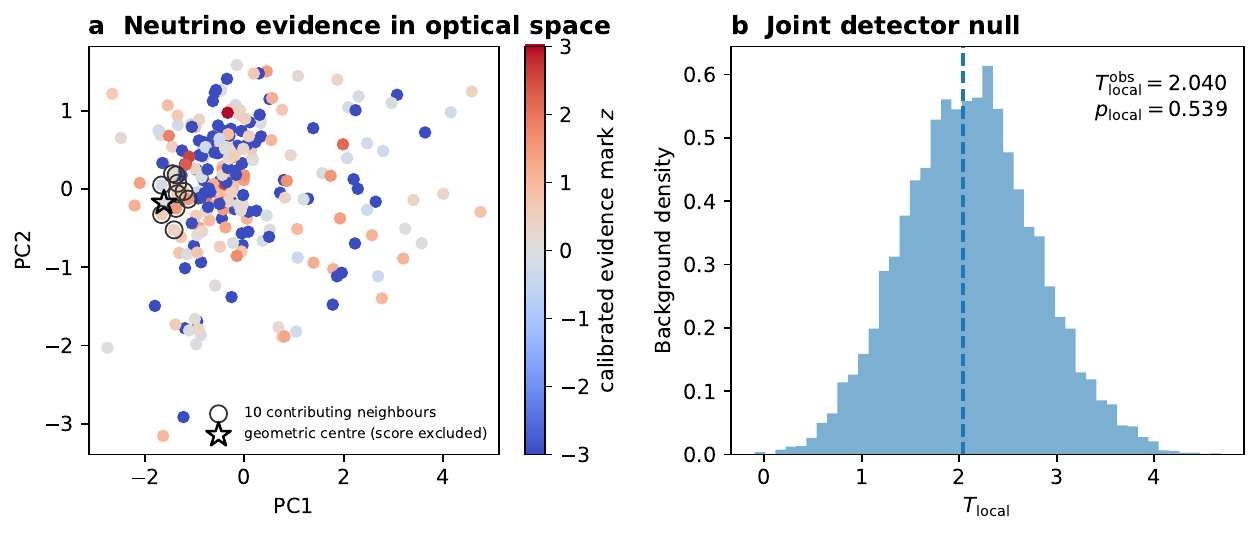}
\caption{\textbf{No significant localized neutrino structure is observed.} \textbf{a}, Frozen PC1--PC2 optical space colored by the source-specific background-calibrated neutrino evidence mark $z$. Open circles mark the ten contributing members of the highest-scoring neighborhood, while the star marks its geometric center. The center score is excluded from the local sum by definition. These markers illustrate the population statistic only and are not candidate counterpart identifications. \textbf{b}, Joint detector-background distribution of $\Tlocal$. The observed value, $\Tlocal^{\rm obs}=2.040$, corresponds to $p_{\rm local}=0.539$.}
\label{fig:primary}
\end{figure*}

For the 241-object IceCube search sample, the frozen $k=10$ localized statistic is
\begin{equation}
\Tlocal^{\rm obs}=2.040.
\end{equation}
The 10,000-trial joint detector-level background gives
\begin{equation}
\boxed{p_{\rm local}=0.539}.
\end{equation}
We therefore find no evidence for a localized enhancement of neutrino likelihood in the tested first-order optical light curve space (Figure~\ref{fig:primary}).

The highest-scoring neighborhood contains SNe~IIb, Ib, Ic, and Ic BL, illustrating that the localized statistic genuinely probes source populations that cross conventional spectroscopic subtype boundaries.
However, neighborhoods with equal or larger $\Tlocal$ occur frequently in the joint IceCube background.
The highest-scoring region is therefore not interpreted as a neutrino counterpart candidate or as evidence for a physically distinct neutrino-emitting subpopulation.

\subsection{No continuous or subtype-defined neutrino structure is detected}
\label{sec:secondary}

The continuous PC1--PC2 gradient statistic is
\begin{equation}
\Tgrad^{\rm obs}=1.297,
\end{equation}
with a joint-background probability
\begin{equation}
\boxed{p_{\rm grad}=0.852}.
\end{equation}
We therefore find no evidence that the calibrated neutrino likelihood varies coherently along a linear direction in the dominant optical light curve subspace.

The predefined spectroscopic-subtype statistic is
\begin{equation}
\Tsubtype^{\rm obs}=-1.340,
\end{equation}
with
\begin{equation}
\boxed{p_{\rm subtype}=0.326}.
\end{equation}
All six subtype sums entering the predefined maximum are negative. This does not imply a physical neutrino deficit: because the source-level likelihood is bounded at non-negative signal strength, the empirical calibrated-score null is discrete and need not be centered at zero. The joint-background probability, rather than the sign of the raw sum, is therefore the relevant inference. Thus, the traditional class-aligned search likewise shows no significant population excess.

The three frozen population hypotheses are summarized in Table~\ref{tab:primary_tests}.
The optical and neutrino results tell a consistent story: spectroscopic subtype and first-order optical morphology organize the sources differently, but neither organization reveals a detectable neutrino-bright subpopulation in the present ZTF--IceCube sample.
Individual subtype statistics are reported in Appendix~\ref{app:robustness}.

\begin{table*}
\centering
\caption{Primary neutrino population tests. The three statistics test distinct source-population organizations and are compared through their own empirical global probabilities rather than through their raw numerical values.}
\label{tab:primary_tests}
\begin{tabular}{lcc}
\hline
Population hypothesis & Observed statistic & $p_{\rm global}$ \\
\hline
Localized optical space & $T_{\rm local}=2.040$ & 0.539 \\
Continuous PC1--PC2 gradient & $T_{\rm grad}=1.297$ & 0.852 \\
Spectroscopic subtype & $T_{\rm subtype}=-1.340$ & 0.326 \\
\hline
\end{tabular}
\end{table*}

\subsection{Robustness and score space constraints}
\label{sec:results_robustness}

\begin{figure*}
\centering
\includegraphics[width=0.90\textwidth]{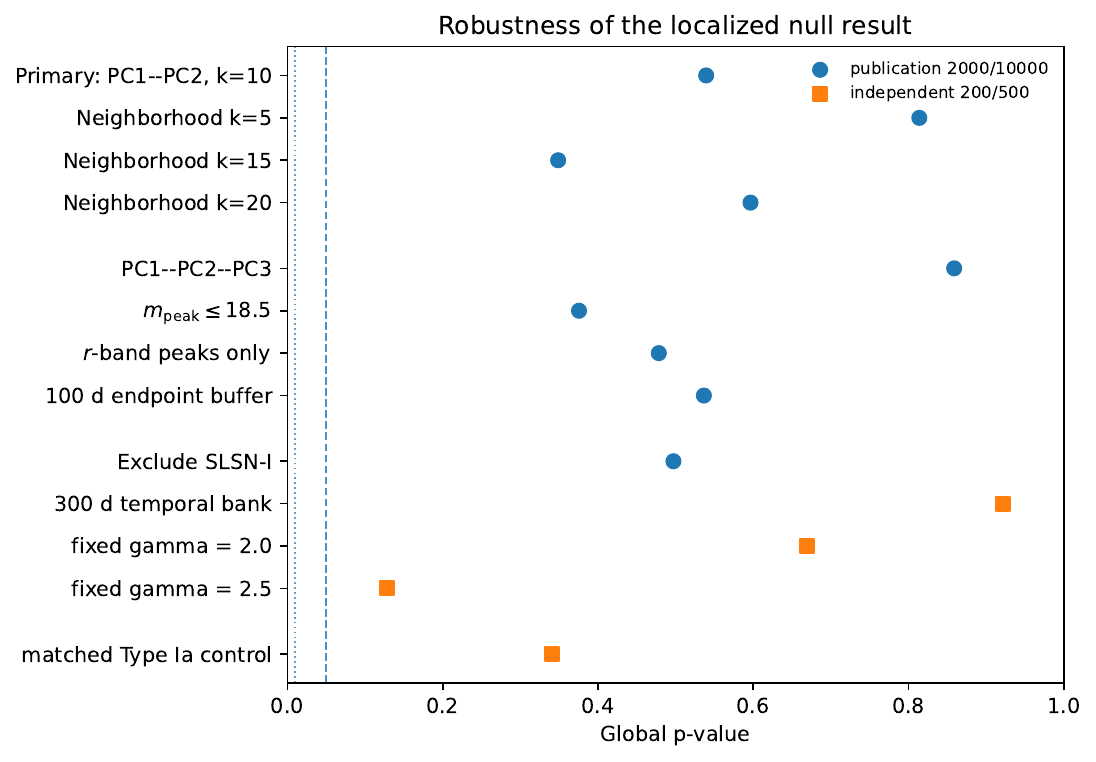}
\caption{\textbf{The localized null result is stable to analysis choices and controls.} Circles show branches evaluated from the publication $B_{\rm cal}=2000$ and $B_{\rm global}=10000$ matrices; squares show independently computed branches using $B_{\rm cal}=200$ and $B_{\rm global}=500$. The dashed and dotted vertical lines mark $p=0.05$ and $p=0.01$, respectively. The square-marker branches use only 500 global trials and therefore have visibly larger finite-Monte-Carlo uncertainty than the publication branches; Table~\ref{tab:robustness} reports the reproducible empirical probabilities, not sub-percent physical precision. No branch approaches a significant population excess.}
\label{fig:robustness}
\end{figure*}

The localized null result is stable across the predefined analysis variations (Figure~\ref{fig:robustness}).
Among the branches evaluated with the publication calibration and joint-background matrices, the global probabilities range from $p=0.349$ to 0.859 when varying the neighborhood scale, optical dimensionality, magnitude selection, peak band, IceTracks endpoint treatment, or inclusion of SLSNe-I.
The independently evaluated 300-day temporal branch, fixed-spectrum analyses, and sky/time-matched Type~Ia negative control are also nonsignificant; their complete results are given in Appendix~\ref{app:robustness} and Table~\ref{tab:robustness}.
The smallest probability among these independent branches is $p=0.128$, obtained for fixed $\gamma=2.5$, and does not alter the primary null conclusion. These independent branches use only 500 global trials, so their quoted probabilities have visibly coarser Monte Carlo precision than the 10,000-trial publication branches.

The composition diagnostics give the same qualitative null outcome (Table~\ref{tab:composition}). For the 201 ordinary IIb/Ib/Ic/Ic BL events, the localized, gradient and subtype probabilities are 0.474, 0.097 and 0.634. For the 13 Ibn/Icn events they are 0.297, 0.176 and 0.449. With only 12 possible neighbors per center, the ten-neighbor statistic in this latter group is closer to a population-wide test than a compact-region test; only Ibn enters its subtype maximum. None of the subset probabilities is below 0.05. These checks address the influence of sample composition on the mark statistics; they do not establish equal sensitivity across explosion channels.

The joint IceCube injections quantify the population enhancements to which the frozen analysis is sensitive.
Table~\ref{tab:sensitivity} gives the injected calibrated-score shifts required for 50\%, 80\%, and 90\% detection power at a global false-positive probability of 1\%.
For the compact 10-NN scenario, the localized statistic reaches these power levels at $\Delta z=1.91$, 2.50, and 2.80, respectively.
The corresponding thresholds are 1.15, 1.48, and 1.67 for the broad PC1 population and 1.16, 1.46, and 1.63 for the Ic BL population.

The observed statistics also constrain the magnitude of a common enhancement within each predefined signal-organization scenario.
Using the one-sided inversion defined in Section~\ref{sec:power_methods}, the approximate 90\% score-shift exclusion scales are
\begin{equation}
\begin{aligned}
\Delta z_{90,{\rm compact}}^{\rm excl}&=1.81, &
\Delta z_{90,{\rm PC1}}^{\rm excl}&=0.39,\\
\Delta z_{90,{\rm IcBL}}^{\rm excl}&=1.01.&&
\end{aligned}
\end{equation}
These quantities should not be confused with the score shifts required for 90\% detection power.
The former are conditioned on the observed value of each statistic through a one-sided inversion of the score-shift sampling distribution, whereas the latter describe the probability of exceeding a fixed detection threshold under repeated signal realizations.
Both are statistical measures in calibrated neutrino-score space rather than limits on neutrino fluence, luminosity, or emitted energy; the former should not be read as a confidence interval on a physical neutrino-emission parameter.
They nevertheless show that the null result is quantitatively informative within this additive-score-shift model: sufficiently strong populations with each of the tested organizations would have been detectable with the present analysis.

\begin{table*}
\centering
\caption{Joint-background score space sensitivity and observed score space constraints. The three detection columns give the injected calibrated-score shift required to reach the specified detection probability at a global false-positive probability of 1\%. The final column gives the approximate one-sided 90\% score-shift exclusion scale derived from the observed statistic. These quantities are defined in calibrated score space and are not physical neutrino-fluence limits.}
\label{tab:sensitivity}
\begin{tabular}{lccccc}
\hline
Injected population & Matched statistic & $\Delta z_{50}^{\rm det}$ & $\Delta z_{80}^{\rm det}$ & $\Delta z_{90}^{\rm det}$ & $\Delta z_{90}^{\rm excl}$ \\
\hline
Compact 10-NN & $T_{\rm local}$ & 1.91 & 2.50 & 2.80 & 1.81 \\
Broad PC1 & $T_{\rm grad}$ & 1.15 & 1.48 & 1.67 & 0.39 \\
Ic BL & $T_{\rm subtype}$ & 1.16 & 1.46 & 1.63 & 1.01 \\
\hline
\end{tabular}
\end{table*}

\subsection{\texorpdfstring{Physical signal recovery and energy constraints}{Physical signal recovery and energy constraints}}
\label{sec:physical_results}

For equal isotropic-equivalent energies in muon neutrinos and antineutrinos of $10^{48}$ erg per source, an $E^{-2}$ spectrum over 1--100 TeV and the peak-centered 30-day profile yield 1.056 expected signal tracks in the full sample. The median source contributes only $1.56\times10^{-3}$ expected tracks at this energy. The dependence on spectral index, energy range and temporal profile is tabulated in Appendix~\ref{app:response_spectral}. At $10^{47}$ erg per source, the reference model gives just 0.106 expected tracks in the entire sample. The probability of no detected signal events is then 90\%, independently of the search statistic.

The bank-maximized source statistic is zero for 82/241 (34.0\%) observed sources and for 36.13\% and 36.17\% of calibration and global source--trial entries. The clipped mark floor ($-3.48$) is reached by 61/241 observed sources and 26.0\% of global-null entries. The pooled null marks have mean $-0.867$ and standard deviation 1.995. The population probabilities are stable under truncation of numerical negative TS values to zero (Appendix~\ref{app:marks_numerical}); we retain the original ranks. The joint null accounts for this discreteness, while the event-level stack avoids the compression of individual likelihoods into ranks.

The observed likelihood stacks are consistent with the background (Table~\ref{tab:stack_observed}). In 24 paired trials at $10^{49}$ and $3\times10^{49}$ erg per source, the physically weighted stack recovers 13/24 and 23/24 realizations at nominal $p\leq0.05$, compared with 4/24 and 17/24 for equal weighting. The localized, gradient and subtype tests recover 1, 3 and 2 trials at the lower energy, and 2, 5 and 2 at the higher energy (Table~\ref{tab:physical_arms}). The physical stack's 23/24 recovery fraction has a 95\% exact binomial interval of 79--100\%. These experiments quantify sensitivity to diffuse equal-energy emission, not to the compact enhancement in score space.

\begin{table}
\centering
\caption{Observed event-level stacking results. Probabilities are test-specific and calibrated with 800 independent background realizations.}
\label{tab:stack_observed}
{\begin{tabular}{lrrr}
\hline
Weights & $\hat n_s$ & $T_{\rm stack}$ & $p$\\
\hline
Equal & 3.71 & 0.395 & 0.0674\\
Physical & 0 & 0 & 1.0000\\
Distance removed & 3.35 & 0.429 & 0.0649\\
\hline
\end{tabular}}
\end{table}

\begin{figure*}
\centering
\includegraphics[width=\textwidth]{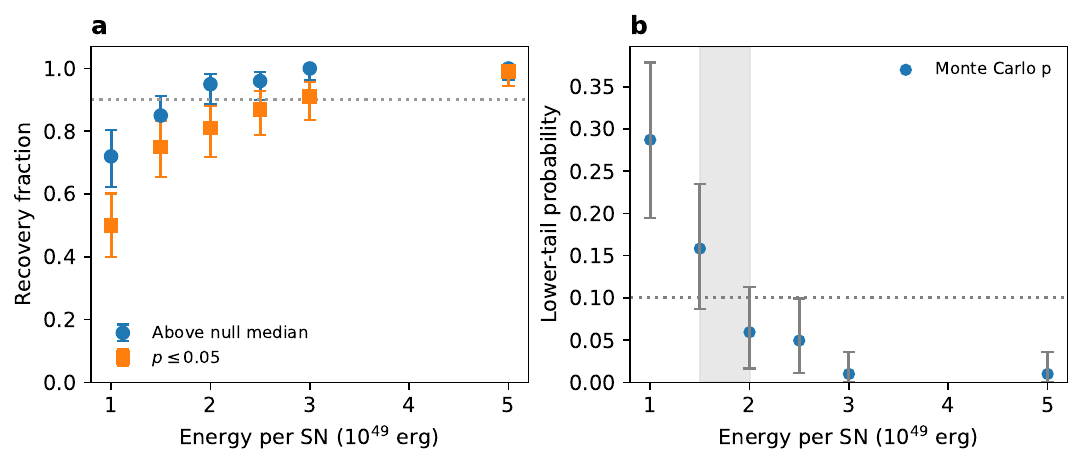}
\caption{Energy dependence of the physical stack for equal per-source emission, an $E^{-2}$ spectrum over 1--100 TeV in the source frame, and a peak-centered Gaussian of width 30 observer-frame days. (a) Recovery fractions at the null median ($T=0$, strict exceedance) and at the nominal 5\% background threshold; error bars are pointwise 95\% exact binomial intervals for 100 realizations at each energy. (b) Lower-tail Monte Carlo probabilities (blue points); gray error bars show 95\% exact binomial intervals for the underlying fractions. The dotted line marks the nominal 90\% exclusion criterion, and the gray band spans the two tested energies on either side of it. No interpolation is used. Energy points share paired realizations.}
\label{fig:physical_energy}
\end{figure*}

The observed physical-stack statistic and the median of its null distribution are both zero. In the independent energy-grid calculation (Figure~\ref{fig:physical_energy}), 15 of 100 realizations at $1.5\times10^{49}$ erg per source and 5 of 100 at $2.0\times10^{49}$ erg return zero TS. Equation~\ref{eq:energy_inversion} therefore gives lower-tail probabilities of 0.158 and 0.059, respectively. The latter energy and all higher tested energies are excluded at the nominal 90\% level; the former is not. For this model, $1.5\times10^{49}$ erg is the highest tested energy not excluded and $2.0\times10^{49}$ erg is the lowest tested energy excluded. At $2.0\times10^{49}$ erg the expected signal comprises 21.1 tracks across the catalogue. Because the observed TS equals the null median, the same grid inversion describes the median expected sensitivity. At $3\times10^{49}$ erg, the detection fraction above the nominal 5\% false-positive threshold is 91/100 (95\% exact binomial interval 84--96\%). This detection-power criterion is distinct from the observed-energy exclusion.

\subsection{\texorpdfstring{Dependence on emitting population and timing}{Dependence on emitting population and timing}}
\label{sec:physical_dependence}

At equal emitted energy, the 60 lowest-PC1 sources contribute 53.0\% of the expected tracks, while the 60 highest-PC1 sources contribute only 3.62\%. Their median luminosity distances are 120 and 392 Mpc. The Spearman correlation of PC1 with $\mu_j$ is $-0.576$, compared with $+0.590$ for luminosity distance and $+0.056$ for $\mu_jD_{L,j}^2$. Writing $R_j=\mu_jD_{L,j}^2$, the ratio of geometric-mean responses of the low- and high-PC1 groups is $17.72=14.02\times1.264$, where the factors are the inverse-square distance contrast and the residual response contrast. The distance term accounts for 91.8\% of the difference in the mean log response between these two groups. Figure~\ref{fig:appendix_response} shows the spatial variation of the response in the frozen optical representation.

At fixed total expectation of 31.69 tracks, the physical stack recovers 11/12 low-PC1 realizations and 4/12 high-PC1 realizations (Table~\ref{tab:physical_arms}); the equal and distance-removed stacks each recover 7/12 in either tail. The different per-emitter energies required are given in Appendix~\ref{app:population_extra}. These experiments fix the total expected signal count. The recovery fractions have substantial binomial uncertainty and are not used to set energy limits for individual channels.

For the matched, early and late timing profiles, the physical stack recovers 23/24, 23/24 and 18/24 realizations, respectively (Table~\ref{tab:physical_arms}). The equal-weight recovery drops from 17/24 to 8/24 for the late profile. Delayed emission can therefore reduce sensitivity. The early model changes both offset and duration; the stacks use a fixed 30-day template, whereas the mark statistics scan three widths. The paired TS distributions are shown in Figure~\ref{fig:appendix_timing}.

\section{Discussion}
\label{sec:discussion}

\subsection{Constraints from the null result}

Previous IceCube searches have found no significant high-energy neutrino excess from stripped-envelope supernovae when the source population is defined through predetermined transient classes or catalogued source sets \citep{Abbasi2023SN,Chang2024}.
Our analysis tests a complementary possibility: that a neutrino-emitting subset exists within this stripped-envelope and related hydrogen-poor sample but is diluted when sources are grouped only according to spectroscopic taxonomy.
We find no evidence for such a population when the same sources are instead tested for localized or smoothly varying neutrino structure in first-order optical light curve space.
The three frozen population hypotheses give $p_{\rm local}=0.539$, $p_{\rm grad}=0.852$, and $p_{\rm subtype}=0.326$.

The result is narrower than a statement that stripped-envelope supernovae do not produce high-energy neutrinos.
At the sensitivity of the present ZTF--IceCube sample, we find no detectable neutrino-bright population that is strongly organized by catalogue peak absolute magnitude and the half-rise and half-fade timescales used here.
In other words, replacing spectroscopic class boundaries with this continuous optical representation does not uncover a population-level excess.

The injections make the scope of this null result quantitative.
On the joint detector background, sufficiently strong enhancements in each of the predefined population geometries would have been recovered.
The approximate one-sided 90\% score-shift exclusion scales under the common additive-score-shift model of Section~\ref{sec:power_methods} are $\Delta z_{90}^{\rm excl}=1.81$, 0.39, and 1.01 for the compact 10-NN, broad-PC1, and Ic BL signal-organization scenarios, respectively (Table~\ref{tab:sensitivity}).
These quantities are defined in calibrated neutrino-score space and should not be interpreted as limits on neutrino fluence, luminosity, or emitted energy.
They instead quantify the magnitude of a coherent enhancement that is disfavoured within each specific population scenario.

To estimate the sensitivity to interaction with low-mass CSM, \citet{Cosentino2025} predict up to about $0.04$ detectable muon-neutrino and antineutrino events above 0.1 TeV for SN~2023ixf at 6.9 Mpc over 50 days. Rescaling that expectation solely by inverse-square distance to our median distance of 149 Mpc gives $\sim8.5\times10^{-5}$ events per source. Applying the same geometric scaling to all 241 catalogue distances gives $\sim0.052$ expected events in total, or only about a 5\% chance of any detected signal under a Poisson model. This estimate assumes the spectrum and detector response of SN~2023ixf for all SNe. Even with an optimal search, emission at this level would remain largely unconstrained. The reference standard-candle energy grid instead probes much more luminous neutrino populations.

For comparison, \citet{Abbasi2023SN} report stripped-envelope muon-neutrino energy constraints of $2.7\times10^{48}$ erg for their longer box-shaped CSM models and $4.5\times10^{48}$ erg for their choked jet scenario (Section 4 of that work). Our stack probes a higher energy scale; differences in the sample, spectral band, timing and detector treatment preclude a like-for-like sensitivity ratio. A universal conversion from $\Delta z$ to emitted energy is not defined, because the empirical ranks respond nonlinearly to stochastic counts, energies, distances and arrival times. The energy exclusion is derived from the physical stack. The sensitivity of the optical population tests is given by the recovery fractions in Table~\ref{tab:physical_arms}.

Several physically plausible neutrino-emitting populations remain compatible with the data.
The neutrino emission may be too weak for the present sample, the emitting fraction may be small, or the signal may depend strongly on geometry or viewing angle.
The characteristic emission timescale may also differ from the three primary Gaussian scales of 10, 30, and 100 days around optical maximum. The primary bank is centered on the catalogue optical peak and does not scan an additional time-lag parameter, so a comparatively narrow neutrino episode systematically displaced from that landmark is not exhaustively tested. The injections in Section~\ref{sec:physical_dependence} quantify this effect for the tested timing offsets.
A more basic limitation is that the variables controlling neutrino production may not be encoded sufficiently well by first-order broadband optical morphology.
The constraint applies to a population that is both detectable and systematically organized by the optical variables tested here; it does not exclude high-energy neutrino production by stripped-envelope supernovae in general.
\subsection{Physical interpretation}

The physical conditions that govern high-energy neutrino production are only indirectly encoded in broadband optical light curves.
In shock-powered scenarios, the neutrino yield depends on the kinetic power dissipated at the shock, the shock velocity, the density and radial extent of the circumstellar medium, the fraction of shock energy transferred to nonthermal particles, and the efficiency with which accelerated hadrons interact before escaping or losing energy through other channels \citep{Murase2014,Petropoulou2017,Murase2019,Murase2024}.
Central engines and relativistic or choked outflows introduce additional dependence on jet energetics, propagation, geometry, and viewing angle \citep{Ando2005,Murase2006,Senno2018,Chang2024}.

By contrast, catalogue peak optical brightness and characteristic rise and decline times are integrated outcomes of several coupled explosion parameters.
Even within stripped-envelope supernovae, similar first-order light curve properties can arise from different combinations of ejecta mass, kinetic energy, radioactive heating, opacity, and circumstellar interaction \citep{Lyman2016,Prentice2016,PrenticeMazzali2017,Taddia2018}.
The mapping from the physical variables that regulate hadronic particle production to the three optical quantities used here is therefore neither unique nor necessarily monotonic.

Different emission channels motivate different regions of this optical space. For ejecta--CSM interaction, relatively luminous events with sustained power deposition are plausible targets if the shocks are sufficiently fast and collisionless and the CSM supplies an efficient hadronic target. An extended dense CSM can sustain the optical and neutrino emission, whereas interaction with a confined shell can produce a bright but rapidly evolving light curve. The latter morphology is particularly relevant to SNe~Ibn and Icn, whose narrow spectral features indicate interaction with helium-rich or hydrogen- and helium-poor material, respectively \citep{Hosseinzadeh2017,Davis2023}. Interaction in SNe~IIb can be much less apparent around the main optical peak, especially when the ejecta encounter material at larger radii.

Interaction-powered supernova models provide a particularly clear example of this degeneracy.
Although \citet{Pitik2023} considered hydrogen-rich interacting SNe rather than the stripped-envelope population studied here, their calculations demonstrate the more general problem: high optical peak luminosity and a favourable rise time can accompany efficient neutrino production but are not sufficient to determine it uniquely.
Different combinations of ejecta kinetic energy, ejecta mass, circumstellar mass, and circumstellar extent can produce similarly promising optical light curves while yielding substantially different neutrino signals.
For some of the optically bright ZTF transients considered in that work, the allowed expected number of IceCube neutrinos spans approximately two orders of magnitude.
Our observational result is consistent with such a many-to-one mapping between first-order optical morphology and the physical conditions relevant to neutrino production.
The shock velocity, inner CSM density, density slope and radial extent are particularly important in these models. The low-mass CSM calculations for hydrogen-rich SN~2023ixf by \citet{Cosentino2025} also illustrate the need to constrain the density profile and extent using the broader light curve evolution. A rapid fade may indicate that the shock has crossed a confined shell, while a prolonged decline or late excess may signal continued interaction. Neither is unique to interaction. The quantitative criteria of these models do not directly transfer to hydrogen-poor progenitors, and their rise times are not the catalogue half-rise times used here.

For choked jet emission, SNe~Ic BL are of particular interest because at least some broad-lined explosions are associated with relativistic outflows. At fixed ejecta mass and opacity, a larger expansion velocity can shorten the photon-diffusion time, so luminous events with relatively short characteristic timescales are a plausible optical region to examine. However, the broad lines are a spectroscopic diagnostic, and the jet energy, choking conditions, orientation, and target photon field need not be encoded in the bulk optical light curve \citep{Galama1998,Modjaz2016,Chang2024}. A choked jet could therefore occur in an optically ordinary stripped-envelope event.

For central engine emission, the bright and broad light curves characteristic of many SLSNe-I motivate examining the high-luminosity, long-timescale end of the distribution. Magnetar spin-down can power such optical emission, while accelerated particles may interact with the expanding ejecta or the radiation field of the wind nebula \citep{KasenBildsten2010,Fang2016Pulsar}. The neutrino spectrum and efficiency depend on the acceleration mechanism, engine parameters, and the evolution of the target and secondary-particle cooling, so neither optical luminosity nor duration guarantees a high neutrino yield in the IceCube energy range.

We thus expect considerable overlap between these regions of the optical space, even for different emission mechanisms.

The relevant temporal information may also be more source dependent than a single optical reference epoch can encode.
Our primary 10, 30, and 100 day temporal scales provide a uniform search around the observed optical maximum, but the phase of maximum hadronic efficiency need not coincide with that maximum.
In interaction- and shock-breakout-powered scenarios, neutrino emission can instead be concentrated near epochs set by shock propagation and circumstellar structure \citep{Pitik2023,Wasserman2026}.
A physically informed, source-dependent temporal model may therefore recover sensitivity that is diluted when all transients are tied to the same optical landmark.
In the hydrogen-rich models of \citet{Pitik2023}, wind-like CSM can yield neutrino peaks delayed relative to optical maximum, while uniform shells can favor earlier emission. The low-mass CSM calculations of \citet{Cosentino2025} illustrate emission concentrated around the early post-breakout phase. The offset experiments in Section~\ref{sec:physical_dependence} quantify the effect of such timing mismatch for the adopted bank.

This points toward observables that probe the interaction region more directly.
Radio and X-ray observations can constrain shock evolution, circumstellar density, and nonthermal particle acceleration in interacting supernovae \citep{Murase2019}.
Most recently, \citet{Gagliardini2026} proposed using the evolution of the X-ray absorbing column together with shock temperatures to reconstruct the circumstellar density profile and shock velocity, thereby predicting both the neutrino signal and a source-specific optimal search window.
Such measurements lie physically closer to the quantities that control hadronic interactions than optical peak luminosity or first-order light curve timescales alone.

The null result does not imply that electromagnetic source information is unhelpful.
It instead points to a more specific question for future searches: which electromagnetic observables track the circumstellar structure, shock dynamics, or central engine activity that set the neutrino yield more directly than broadband optical morphology does?

\subsection{Population geometry and test sensitivity}

The score space injection experiments also show why the population definition matters.
In the compact 10-NN benchmark, the localized optical space statistic is substantially more powerful than the subtype statistic.
For an injected Ic BL signal the ordering reverses, while a broad signal along PC1 is best recovered by the gradient statistic.

This does not make continuous source-space searches intrinsically superior to class-based stacking.
Spectroscopic taxonomy contains genuine physical information about supernova ejecta and composition \citep{Filippenko1997,Modjaz2014,Modjaz2016,Liu2016}, and a class-based statistic is the right matched test when neutrino production follows those boundaries.
Taxonomy is one physically motivated hypothesis for the organization of the source population, not a guarantee that the variables controlling messenger production follow the same partition.

This distinction is particularly relevant for multimessenger searches.
Transient classes are primarily defined through electromagnetic observables, whereas high-energy neutrino production depends more directly on particle acceleration, target density, shock dynamics, and central engine properties.
These quantities may correlate with spectroscopic class without being uniquely determined by it.
A neutrino-emitting population can therefore, in principle, be distributed across several conventional classes while remaining compact or smoothly varying in a different observable or physical source space.

The broad-PC1 injection illustrates that these alternatives need not be mutually exclusive.
The gradient statistic provides the highest power for this signal organization, but the subtype statistic also remains sensitive because spectroscopic subtype and optical light curve position contain overlapping information.
Rather than choose a single universal population definition, a practical strategy is to test a small set of physically motivated, independently specified population hypotheses and calibrate each against its complete global null.

A well-constructed stacking analysis can still lose sensitivity if the assumed grouping of sources is poorly matched to the true signal population.
The benchmark injections show the converse as well: when the assumed population geometry matches the signal, the corresponding statistic can strongly outperform mismatched alternatives.
For multimessenger searches, the population definition is therefore part of the signal hypothesis itself, not merely a bookkeeping choice inherited from taxonomy.

The physical injection and likelihood-stacking benchmarks in Sections~\ref{sec:physical_results} and \ref{sec:physical_dependence} test a complementary question. The physically weighted stack is well matched to equal intrinsic energy but can lose sensitivity when the emitters are concentrated among low-weight sources. The received signal geometry can differ from that of the intrinsic emitting population because of distance and detector response.

\subsection{Effect of the joint detector background}

The idealized benchmark and the joint IceCube background agree on which statistic is best matched to each signal geometry, but not on the score space sensitivity.
The independent-score calculation is systematically optimistic.
For the population and power levels that can be compared directly, achieving the same 50\%--80\% detection probability requires an injected score shift approximately $1.6$--$2.3$ times larger when the full detector-level background is used.

This difference arises because source-specific calibration does not make the population likelihood equivalent to a collection of independent standard-normal measurements.
The source scores remain embedded in a joint detector background in which different transients can share IceCube events, have overlapping temporal windows, and experience correlated sky- and time-dependent detector structure.
The empirical source-score distributions and their cross-source covariance are therefore more complicated than the independent-score approximation used in the idealized benchmark.

This is a useful division of labor.
Simple score space simulations are sufficient for comparing population hypotheses and choosing a matched statistic.
Quantifying sensitivity to the prescribed score perturbations requires injections against a background that preserves the detector and source correlations present in the real analysis.

The factor of $1.6$--$2.3$ is specific to this source sample, temporal model, detector response, and set of statistics; it is not a universal correction for IceCube searches.
The practical lesson is simply that independent-source forecasts can rank competing methods correctly while still overstating their sensitivity to the prescribed score shifts.
Physical sensitivity requires event-level signal injections, such as those in Section~\ref{sec:physical_methods}.
Boundary mass and clipping are additional departures from the independent Gaussian model; the factor of 1.6--2.3 applies only to the prescribed score perturbations.

\subsection{Selection effects}

The optical representation describes the observed BTS population rather than a volume-complete intrinsic population of stripped-envelope supernovae.
The BTS is magnitude limited, and our additional requirement of finite, uncensored measurements of peak absolute magnitude and both half-maximum timescales further favours well-sampled transients \citep{Perley2020}.
Selection effects are therefore expected to be encoded in the optical coordinates themselves.

This behavior is visible in the IceCube search sample.
The first three principal components correlate with redshift at $\rho=0.590$, $-0.407$, and $-0.270$, respectively.
Because peak absolute magnitude is one of the defining optical variables, a distance-related gradient in a magnitude-limited sample is not surprising.
The peak-magnitude coordinate is also a catalogue-level quantity corrected for Galactic extinction and a basic $k$-correction but not for a uniform host-extinction estimate, so dust and redshift-systematic effects can contribute additional astrophysical scatter in this axis.
The important distinction is that such a gradient affects the astrophysical sensitivity and interpretation of the search, but does not by itself invalidate the empirical null significance.

Our population probabilities are conditional on the observed BTS source set and its frozen optical geometry.
Source positions, peak epochs, distances, subtype labels, and optical coordinates are held fixed in every global background realization, while the detector-level neutrino background is regenerated and the complete population statistic is recomputed.
The resulting $p$-values therefore ask whether the observed neutrino evidence is unusually structured within this particular source population.
A correlation between optical position and distance is present equally in the observed and background evaluations and is not removed or re-estimated after unblinding.

The same statement does not imply uniform physical sensitivity across optical space.
For a fixed intrinsic neutrino luminosity, a more distant supernova produces a smaller flux at Earth, and the magnitude-limited BTS selection means that distance is not distributed uniformly throughout the optical representation.
Source-specific calibration equalizes the interpretation of background fluctuations, not the detectability of identical intrinsic neutrino emission.
The score space limits and injection efficiencies reported here should therefore be interpreted as properties of the observed ZTF--IceCube sample rather than as distance-independent constraints on the intrinsic stripped-envelope population.

The optical coordinates also show no appreciable correlation with the detector coordinates most directly relevant to the neutrino analysis.
Across PC1--PC3, the absolute Spearman correlation with declination is below 0.034 and that with optical peak epoch is below 0.109.
The tested optical space therefore contains a clear distance-selection gradient but does not simply reproduce the dominant sky- or time-dependent structure of the IceCube response.

The response decomposition in Section~\ref{sec:physical_dependence} quantifies this effect: removing the geometric distance factor reduces the PC1--response correlation from $-0.576$ to $+0.056$. Inverse-square weighting improves sensitivity to the equal-energy benchmark but does not correct the optical selection function.

The frozen optical representation is also influenced by the photometrically distinctive SLSN-I population. As quantified in Appendix~\ref{app:pca_stability}, an optical-only refit after removing SLSNe-I leaves PC1 nearly unchanged but changes PC2 more appreciably and yields a mean $k=10$ neighborhood overlap of 0.559 on the same remaining source set. Accordingly, the $p=0.497$ robustness branch obtained by excluding SLSNe-I from the neutrino source list should be read as a composition test within the prespecified frozen geometry, not as a test of a newly refitted optical representation.

As an additional check on the strongest survey-threshold effects, restricting the sample to transients with $m_{\rm peak}\leq18.5$, where the BTS spectroscopic completeness is highest, gives a nonsignificant result of $p=0.376$.
Together with the other robustness branches, this supports the interpretation that the reported null is not driven by a narrow selection boundary.
Nevertheless, the appropriate scope of the result remains conditional: it applies to the observed, well-characterized BTS stripped-envelope population tested here and should not be extrapolated directly to a volume-complete population without modeling the optical selection function and distance-dependent neutrino sensitivity.

\subsection{Future source representations}

The next step is not necessarily to increase the dimensionality of the optical feature space.
Additional phenomenological light curve parameters may improve the description of electromagnetic diversity, but they can preserve the same underlying degeneracies if the quantities that regulate neutrino production are only indirectly encoded in broadband photometry.
The goal is to move the source representation closer to the physical conditions that govern particle acceleration and hadronic interactions.

A useful hierarchy is to distinguish phenomenological observables from physical proxies and from model-derived source properties.
The three quantities used in the present analysis provide a uniformly catalogue-defined, minimally model-dependent description of first-order optical morphology.
Spectroscopic line velocities and interaction signatures can move one step closer to ejecta and circumstellar dynamics, while radio and X-ray observations can constrain shock evolution, ambient density, absorption, and nonthermal emission more directly \citep{Murase2019,Gagliardini2026}.
The light curve after peak can help distinguish short-lived interaction from continued energy deposition: slope changes, late excesses above radioactive decay, and the emergence or disappearance of narrow interaction lines help constrain the CSM extent and density structure. In engine candidates, nebular spectra and persistent high-energy emission can constrain ejecta transparency and continued energy input. Such diagnostics are more directly relevant to the duration and efficiency of hadronic emission than a single half-fade time, although they require adequate follow-up and physical modeling.
Host and environmental properties can also encode progenitor conditions that are not apparent in the transient light curve itself.

Ultimately, a physically motivated population representation could be constructed from inferred quantities such as shock velocity, circumstellar density and radial extent, ejecta kinetic energy, or indicators of central engine activity rather than from transient taxonomy alone.
Such coordinates would not eliminate model dependence, but they would place the population test closer to the variables that enter calculations of particle acceleration and neutrino production.
A source-specific physical model could go further by predicting not only the relative likelihood of strong neutrino emission but also its characteristic temporal window.

The statistical principle of the present analysis should remain unchanged as the source representation becomes richer.
The electromagnetic or physical representation should be constructed without reference to the neutrino data, frozen before the messenger search is evaluated, and only then combined with the source-level neutrino likelihood.
This separation prevents the source representation from adapting to background fluctuations in the messenger data and preserves a well-defined global null.
The same statistical setup can accommodate higher-dimensional observables, physically motivated model parameters, or machine-learned source embeddings, provided that their construction is independent of the neutrino associations being tested.

Richer representations will also introduce new selection effects.
X-ray, radio, and densely sampled spectroscopic observations are typically available for non-random subsets of transient populations, and follow-up decisions can themselves depend on unusual source properties.
Future searches will therefore need to balance increased physical informativeness against heterogeneous coverage, missing data, and follow-up selection.
The uniformly catalogue-defined BTS representation used here provides an intentionally simple baseline against which such gains can be measured.

For stripped-envelope supernovae, the next useful source coordinates are likely to move beyond first-order light curve shape toward quantities that probe circumstellar structure, shock dynamics, geometry, and central engine activity more directly.

\section{Conclusions}
\label{sec:conclusion}

We searched for high-energy neutrino structure in an optical representation of 241 stripped-envelope and related hydrogen-poor transients from the ZTF Bright Transient Survey. The representation uses only catalogue peak absolute magnitude and half-rise and half-fade timescales and is fixed without reference to the neutrino data. In this space, the ordinary IIb/Ib/Ic/Ic BL subtypes overlap globally but retain measurable local coherence.

With the public IceCube IceTracks-DR2 data, none of the three prespecified population tests is significant: $p_{\rm local}=0.539$, $p_{\rm grad}=0.852$, and $p_{\rm subtype}=0.326$. Thus, at the sensitivity of the present ZTF--IceCube sample, we do not find a neutrino-bright population that is strongly organized by these first-order optical light curve properties.

The injection tests in score space clarify what the search gains from going beyond a single subtype stack. A compact population in optical space is best recovered by the localized statistic, a broad continuous population by the gradient statistic, and an Ic BL population by the subtype statistic. The same ordering survives the realistic joint IceCube background, although larger score shifts are required than in independent-score simulations. 

The supplementary event-level stacks also give no significant excess. Under the equal-energy reference model in Section~\ref{sec:physical_methods}, the physically weighted stack excludes $2\times10^{49}$ erg per source at the nominal 90\% level on the tested grid. Weak emission of the scale predicted for low-mass CSM interaction remains below the sensitivity of this sample.

The null result therefore leaves open neutrino production by stripped-envelope supernovae while pointing to a practical next step: build future source spaces from observables that trace circumstellar structure, shock dynamics, geometry, or central engine activity more directly than first-order broadband light curve shape.

\begin{acknowledgments}
S.Y. acknowledges funding from the National Natural Science Foundation of China under Grant Nos. 12303046, 12433001, the Startup Research Fund of Henan Academy of Sciences under Grant No. 242041217, and the Joint Fund of Henan Province Science and Technology R\&D Program under Grant No. 235200810057.

We thank the Zwicky Transient Facility Bright Transient Survey team for constructing and maintaining the spectroscopic transient sample and associated public data products used in this work.

Based on observations obtained with the Samuel Oschin Telescope 48-inch and the 60-inch Telescope at Palomar Observatory as part of the Zwicky Transient Facility project.
ZTF is a public-private partnership, with equal support from the ZTF Partnership and the U.S. National Science Foundation under Award 2407588.

This work makes use of the publicly released IceCube IceTracks-DR2 data and instrument-response products.
We thank the IceCube Collaboration for making this 14-year track-event dataset available to the community through the Harvard Dataverse and for providing benchmark analyses and documentation accompanying the release \citep{Abbasi2026DR2}.
The neutrino likelihood analysis was implemented with the open-source SkyLLH framework \citep{Kontrimas2022,Bellenghi2024}.

ChatGPT (OpenAI) was used to assist with language editing and the development of analysis scripts. The author takes responsibility for the scientific content, code, and results.

The analysis and figure-generation code, frozen optical inputs, and compact numerical products used to reproduce the reported results are available at \url{https://github.com/saberyoung/supernovae-nu/tree/v2.0.0}.
\end{acknowledgments}

\software{
SkyLLH \citep{Kontrimas2022,Bellenghi2024},
Astropy \citep{Astropy2022},
Matplotlib \citep{Hunter2007},
NumPy \citep{Harris2020},
pandas \citep{McKinney2010},
SciPy \citep{Virtanen2020},
scikit-learn \citep{Pedregosa2011}
}

\section*{Data and Code Availability}
The neutrino analysis uses the public IceCube IceTracks-DR2 data release \citep{Abbasi2026DR2}, and the optical transient properties are derived from the ZTF Bright Transient Survey \citep{Perley2020}. The analysis code, frozen optical sample, Monte Carlo configuration and compact numerical products for this work are available at \url{https://github.com/saberyoung/supernovae-nu/tree/v2.0.0}. The repository includes scripts for reproducing the figures and regenerating the detector-level Monte Carlo. The IceTracks-DR2 event and detector-response files are not redistributed.

\appendix

\section{Optical representation and geometry stability}
\label{app:pca}

\subsection{PCA coefficients and representation stability}
\label{app:pca_stability}

The standardized PCA component coefficient vectors in the variable order $(M_{\rm peak},\log_{10}\trise,\log_{10}\tfade)$ are
\begin{align*}
{\rm PC1}&=(-0.571,\ 0.550,\ 0.610),\\
{\rm PC2}&=(0.630,\ 0.770,-0.105),\\
{\rm PC3}&=(0.527,-0.324,\ 0.786).
\end{align*}
The corresponding explained-variance fractions are 0.618, 0.218, and 0.164.
PCA component signs are conventional: multiplying an entire component by $-1$ changes neither pairwise distances nor any of the three observed-data population statistics. The broad-PC1 power benchmark is different because its injected membership is defined by the frozen upper-tail convention; its quoted sensitivity is therefore explicitly conditional on that frozen sign orientation.

To assess finite-sample stability, we bootstrap-resample the 384-object optical reference population with replacement 1000 times, refit both the standardization and PCA transformation in each resample, align component signs to the reference solution, and project the fixed source list through the refitted transformation.
We compare the resulting coordinates with the reference coordinates and, for the 241-source IceCube-overlap subset, compare each object's ten-neighbor set with its reference ten-neighbor set.
The median coordinate correlations with the reference solution are 0.9998 for PC1 and 0.9918 for PC2, and the median mean overlap of the ten-neighbor sets is 0.816.
These bootstrap quantities measure sensitivity to the finite optical reference population; they are not a propagation of individual photometric measurement errors.
A leave-one-subtype-out refit identifies SLSNe-I as the largest influence on the second principal direction. Table~\ref{tab:loso_pca} reports the coordinate and neighborhood changes for each omitted subtype. For each row, the frozen and refitted neighborhoods are both reconstructed on the same remaining source set, so the overlap isolates the effect of refitting the representation from the trivial effect of removing sources. Removing SLSNe-I leaves PC1 almost unchanged but reduces the PC2 coordinate correlation to 0.923; among the remaining 214 IceCube-overlap sources, the mean overlap of the refitted and frozen ten-neighbor sets is 0.559 (median 0.6). Thus the SLSN-I robustness branch used in the neutrino analysis should be interpreted as a population-composition test in the frozen geometry, not as evidence that a representation refitted without SLSNe-I would yield the same local neighborhood graph. A refitted post-unblinding geometry is not promoted to an alternative primary search.

The frozen representation uses the observer-frame BTS catalogue timescales.
As a post-unblinding optical-only diagnostic, we instead replace both timescales by $t/(1+z)$, refit the standardization and PCA without using the IceCube observations, and compare with the frozen solution.
The absolute coordinate correlations are 0.9974, 0.9934, and 0.9939 for PC1, PC2, and PC3, respectively.
Within the 241-source search sample, the mean overlap of the frozen and rest-frame $k=10$ neighborhoods is 0.828 (median 0.8).
The first-order geometry is therefore insensitive to the observer-frame versus rest-frame convention at the level relevant to the present search; the frozen primary analysis is not redefined after unblinding.

\begin{table*}
\centering
\caption{Leave-one-subtype-out stability of the optical representation. Coordinate correlations are computed for the remaining reference objects after sign alignment to the frozen PCA solution. For the final column, both the frozen and refitted $k=10$ PC1--PC2 neighborhoods are reconstructed on the same remaining IceCube-overlap source set, isolating the geometry change from source removal.}
\label{tab:loso_pca}
\begin{tabular}{lrrrr}
\hline
Omitted subtype & $N_{\rm ref}$ & $r({\rm PC1})$ & $r({\rm PC2})$ & Mean $k=10$ overlap \\
\hline
SN Ic BL & 330 & 0.99997 & 0.99315 & 0.846 \\
SN Ic    & 277 & 0.99988 & 0.98627 & 0.814 \\
SN Ib    & 305 & 0.99997 & 0.99985 & 0.968 \\
SN IIb   & 308 & 0.99984 & 0.98089 & 0.722 \\
SLSN-I   & 334 & 0.99983 & 0.92295 & 0.559 \\
SN Ibn   & 368 & 0.99986 & 0.99774 & 0.892 \\
SN Icn   & 382 & 1.00000 & 0.99936 & 0.930 \\
\hline
\end{tabular}
\end{table*}

\subsection{Dependence on neighborhood size}
\label{app:k_robustness}

The primary localized statistic uses $k=10$ nearest neighbors in the frozen PC1--PC2 optical space.
This scale was fixed before examining the real neutrino result and was chosen to remain local while averaging over a non-negligible number of sources.
For $N=241$, a ten-neighbor region contains approximately 4.1\% of the search sample.
Repeating the full global-significance calculation at fixed $k=5$, 15, and 20 gives $p_{\rm global}=0.814$, 0.349, and 0.596, respectively, compared with 0.539 for the primary $k=10$ statistic.
Changing $k$ changes the physical scale of the localized population hypothesis, so variation in the numerical $p$-value is expected; no predefined scale yields evidence for an excess.
The neighborhood-size results are included with the complete robustness summary in Table~\ref{tab:robustness}.

\section{Additional optical diagnostics}
\label{app:optical}

Table~\ref{tab:optical_diagnostics} summarizes the global separation and local subtype-coherence diagnostics for the ordinary four-class and six-class samples.
The ordinary IIb/Ib/Ic/Ic BL population is the primary taxonomy diagnostic because the more photometrically distinctive Ibn and SLSN-I populations can increase apparent separability.

\begin{table*}
\centering
\caption{Optical taxonomy diagnostics in the frozen light curve representation. The permutation probability is the fraction, with the standard $+1$ correction, of 10,000 random subtype-label permutations with mean ten-neighbor purity at least as large as observed.}
\label{tab:optical_diagnostics}
\begin{tabular}{lrrrrrr}
\hline
Sample & $N$ & Silhouette PC12 & Silhouette PC123 & $P_{10}^{\rm obs}$ & $P_{10}^{\rm rand}$ & Permutation $p$ \\
\hline
IIb/Ib/Ic/Ic BL & 316 & -0.043 & -0.026 & 0.291 & 0.262 & 0.0039 \\
+ Ibn + SLSN-I & 382 & -0.011 & 0.007 & 0.330 & 0.198 & $1.0\times10^{-4}$ \\
\hline
\end{tabular}
\end{table*}

For the six-class comparison, none of the 10,000 shuffled-label realizations reaches the observed purity; with the stated $+1$ correction this is reported as $1/10001\simeq1.0\times10^{-4}$ rather than as a zero probability.

The descriptive selection and detector-coordinate correlations for the 241-object IceCube search sample are given in Table~\ref{tab:corr}.

\begin{table}
\centering
\caption{Spearman correlations between optical coordinates and sample variables.}
\label{tab:corr}
\begin{tabular}{lrrrr}
\hline
& redshift & $m_{\rm peak}$ & declination & peak epoch \\
\hline
PC1 & 0.590 & 0.207 & -0.034 & -0.108 \\
PC2 & -0.407 & 0.022 & -0.010 & 0.032 \\
PC3 & -0.270 & 0.034 & -0.020 & -0.003 \\
\hline
\end{tabular}
\end{table}

\section{Idealized and joint-background score space power}
\label{app:power}

\begin{figure}
\centering
\includegraphics[width=\columnwidth]{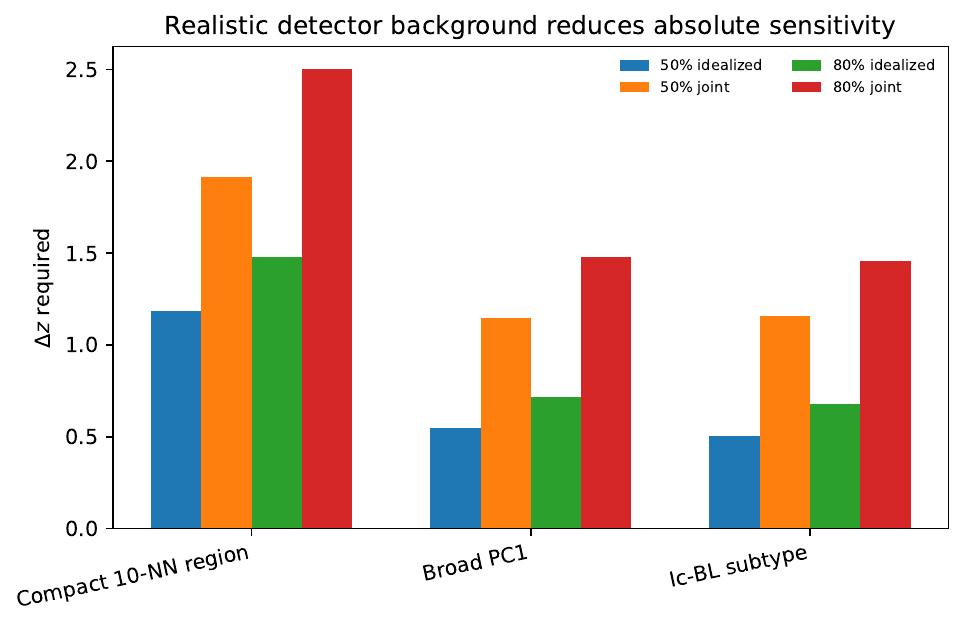}
\caption{\textbf{Idealized and joint-background score space sensitivity.} Injected score shift required for 50\% and 80\% detection power at a global false-positive probability of 1\% for the statistic matched to each frozen signal-organization scenario.}
\label{fig:realism}
\end{figure}

Figure~\ref{fig:realism} compares the matched-statistic effect sizes required for 50\% and 80\% detection power in the pre-unblinding independent-score benchmark and in score space injections evaluated on the final joint IceCube background.
The realistic joint background requires a larger effect in all three publication population geometries while preserving the matched-statistic ordering.
For the compact 10-NN, broad-PC1, and Ic BL scenarios, the joint-to-idealized ratios at 50\% power are 1.62, 2.10, and 2.31, respectively; at 80\% power they are 1.69, 2.06, and 2.15.
The comparison changes the background model, not the meaning of $\Delta z$: in both cases the injected signal is a calibrated-score shift rather than an event-level neutrino simulation.

\begin{table}
\centering
\caption{Selected pre-unblinding idealized power comparisons quoted in Section~\ref{sec:results_power}. All entries are detection probabilities at a global false-positive probability of 1\%; these values compare statistic--signal matching and are not the final detector-background sensitivity.}
\label{tab:idealized_crosspower}
\begin{tabular}{lcccc}
\hline
Injected geometry & $\Delta z$ & $\mathcal{P}_{\rm local}$ & $\mathcal{P}_{\rm grad}$ & $\mathcal{P}_{\rm subtype}$ \\
\hline
Compact 10-NN & 1.50 & 0.823 & 0.064 & 0.082 \\
Broad PC1 upper tail  & 0.75 & 0.633 & 0.857 & 0.842 \\
Ic BL subtype         & 1.00 & 0.228 & 0.020 & 0.998 \\
\hline
\end{tabular}
\end{table}

\section{Additional robustness and subtype statistics}
\label{app:robustness}

Table~\ref{tab:robustness} gives the complete localized-search robustness summary.
The first nine rows use the publication $B_{\rm cal}=2000$ and $B_{\rm global}=10000$ matrices or deterministic subsets of those matrices.
The 300-day temporal, fixed-spectrum, and sky/time-matched Type~Ia branches use separately validated $B_{\rm cal}=200$ and $B_{\rm global}=500$ ensembles and are therefore not combined numerically with the publication matrices.

\begin{table*}
\centering
\caption{Robustness and negative-control results for the localized population search.}
\label{tab:robustness}
\begin{tabular}{llll}
\hline
Branch & Main change & $p_{\rm global}$ & Ensemble \\
\hline
Primary & PC1--PC2, $k=10$ & 0.539 & 2000/10000 \\
$k=5$ & neighborhood scale & 0.814 & 2000/10000 \\
$k=15$ & neighborhood scale & 0.349 & 2000/10000 \\
$k=20$ & neighborhood scale & 0.596 & 2000/10000 \\
PC1--PC2--PC3 & representation dimensionality & 0.859 & 2000/10000 \\
$m_{\rm peak}\leq18.5$ & bright optical subsample & 0.376 & 2000/10000 \\
$r$-band peaks only & peak-band selection & 0.478 & 2000/10000 \\
100-day endpoint buffer & IceTracks edge treatment & 0.536 & 2000/10000 \\
Exclude SLSN-I & population composition & 0.497 & 2000/10000 \\
300-day temporal bank & add $\sigma_t=300$ d & 0.922 & 200/500 \\
Fixed $\gamma=2.0$ & neutrino spectrum & 0.669 & 200/500 \\
Fixed $\gamma=2.5$ & neutrino spectrum & 0.128 & 200/500 \\
Sky/time-matched Type~Ia & external negative control & 0.341 & 200/500 \\
\hline
\end{tabular}
\end{table*}

The Type~Ia matching variables should not be interpreted as equally well balanced after matching. The declination and peak-epoch distributions closely reproduce those of the stripped-envelope search sample (two-sample KS statistics $D=0.025$ and 0.029, respectively), whereas the redshift distribution remains substantially different: the median redshifts are 0.068 for the Ia control and 0.034 for the stripped-envelope sample, with $D=0.519$ for $\log_{10}z$. We therefore interpret the Ia result as an external control on sky/time exposure and analysis machinery, not as a distance-matched population control.

The individual subtype empirical probabilities are 0.274 for IIb, 0.489 for Ib, 0.654 for Ic, 0.486 for Ic BL, 0.449 for Ibn, and 0.053 for SLSN-I; the two-object Icn sample gives 0.772 descriptively.
The raw subtype statistics for all six classes entering the predefined maximum are negative, including $T_{\rm SLSN-I}=-1.340$.
The SLSN-I probability of 0.053 does not meet the nominal 5\% threshold, and the global maximum-over-subtypes probability is 0.326. The negative raw sums reflect the non-centered mark null and do not determine the significance by themselves.

\begin{table*}
\centering
\caption{Composition diagnostics using the frozen optical transformation and original joint background. The probabilities are conditional on each subset, not corrected across subsets.}
\label{tab:composition}
{\begin{tabular}{lrrrr}
\hline
Sample & $N$ & $p_{\rm local}$ & $p_{\rm grad}$ & $p_{\rm subtype}$\\
\hline
Full sample & 241 & 0.539 & 0.852 & 0.326 \\
IIb/Ib/Ic/Ic BL & 201 & 0.474 & 0.097 & 0.634 \\
IIb/Ib/Ic & 167 & 0.349 & 0.117 & 0.413 \\
Ibn/Icn & 13 & 0.297 & 0.176 & 0.449 \\
Exclude SLSNe-I & 214 & 0.497 & 0.200 & 0.535 \\
SLSNe-I only & 27 & 0.486 & 0.928 & 0.053 \\
\hline
\end{tabular}}
\end{table*}

\section{\texorpdfstring{Additional physical injection and sensitivity tests}{Additional physical injection and sensitivity tests}}
\label{app:physical_diagnostics}
We provide additional results from the physical-response calculation, independent stacked-null calibration and event-level injections described in Section~\ref{sec:physical_results}. All use the same frozen optical representation; the results below are supplementary, and do not define additional primary discovery tests.

\subsection{\texorpdfstring{Recovery across the six statistics and emitting populations}{Recovery across the six statistics and emitting populations}}
\label{app:population_extra}
\begin{table*}
\centering
\caption{Recovery counts at nominal test-specific $p\leq0.05$ for equal-energy, emitting-population and timing experiments. $B$ denotes realizations per arm. The population experiment fixes the expected total at 31.69 tracks; timing fixes each realized set of detected events. Early and late centers are $-30$ and $+60$ observer-frame days from peak. The matched timing arm and the diffuse population arm reuse the high-energy experiment. The population arms use common backgrounds; the timing arms reuse each detected set. These are exploratory recovery counts, not independent comparisons across arms. Pointwise exact binomial intervals are provided in the accompanying numerical table.}
\label{tab:physical_arms}
{\begin{tabular}{lrrrrrrr}
\hline
Arm & $B$ & Equal & Physical & Distance removed & $T_{\rm local}$ & $T_{\rm grad}$ & $T_{\rm subtype}$\\
\hline
No signal & 24 & 1 & 2 & 1 & 1 & 2 & 1 \\
$10^{49}$ erg/SN & 24 & 4 & 13 & 4 & 1 & 3 & 2 \\
$3\times10^{49}$ erg/SN & 24 & 17 & 23 & 16 & 2 & 5 & 2 \\
\hline
All sources & 12 & 7 & 11 & 6 & 1 & 3 & 1 \\
Random 60 & 12 & 8 & 12 & 8 & 1 & 2 & 1 \\
Low PC1 (60) & 12 & 7 & 11 & 7 & 2 & 3 & 1 \\
High PC1 (60) & 12 & 7 & 4 & 7 & 2 & 1 & 1 \\
\hline
Peak, 30 d & 24 & 17 & 23 & 16 & 2 & 5 & 2 \\
Early, 5 d & 24 & 15 & 23 & 16 & 1 & 5 & 2 \\
Late, 30 d & 24 & 8 & 18 & 10 & 1 & 5 & 2 \\
\hline
\end{tabular}}
\end{table*}

Table~\ref{tab:physical_arms} gives the complete six-statistic recovery counts. The equal-energy experiments use 24 independent backgrounds, while the population experiment uses the first 12 of these. For the latter, the expected total is fixed at 31.69 tracks, using the reference spectrum and 30-day peak-centered temporal profile. The diffuse arm includes all 241 sources, the random arm selects 60 sources for each realization, and the two tail arms use the 60 lowest and 60 highest PC1 sources, respectively. The common energy per emitting source is adjusted using the sum of the selected responses. This requires $3.00\times10^{49}$ erg for diffuse emission, $5.66\times10^{49}$ erg for the low-PC1 group and $8.29\times10^{50}$ erg for the high-PC1 group; the random-group energy varies with membership. All six searches retain the full source set. Thus these trials isolate the effects of the distribution of signal contributions at fixed total expectation, not at fixed intrinsic energy. The high-PC1 energy is an illustrative normalization, not a physical prediction. The exact 95\% binomial intervals for physical-stack recovery in the two PC1 tails are 61.5--99.8\% (11/12) and 9.9--65.1\% (4/12), underscoring the limited precision of this comparison.

\subsection{\texorpdfstring{Detector response for different spectra and temporal profiles}{Detector response for different spectra and temporal profiles}}
\label{app:response_spectral}
Table~\ref{tab:response_spectral} reports the integrated expected track counts for the full catalogue, calculated using the effective area and uptime in Section~2.9. For a fixed total emitted energy, the spectral index and energy bounds affect both the normalization of the spectrum and the fraction of energy in IceCube's sensitive band. The temporal profiles change the fraction of emission covered by detector uptime. These are count expectations, not detection probabilities or energy exclusions.
\begin{table*}
\centering
\caption{Expected detected tracks for equal isotropic-equivalent muon-neutrino and antineutrino energy of $10^{48}$ erg per source. Energy bounds are in the source frame; Gaussian offsets and standard deviations are in observer-frame days relative to optical maximum.}
\label{tab:response_spectral}
{\begin{tabular}{lrrrr}
\hline
 & \multicolumn{2}{c}{1--100 TeV} & \multicolumn{2}{c}{0.1 TeV--100 PeV} \\
$(\Delta t,\sigma_t)$ (d) & $\gamma=2$ & $\gamma=2.5$ & $\gamma=2$ & $\gamma=2.5$ \\
\hline
$(0,10)$ & 1.0581 & 0.8489 & 0.5850 & 0.3208 \\
$(0,30)$ & 1.0565 & 0.8477 & 0.5834 & 0.3203 \\
$(0,100)$ & 1.0531 & 0.8452 & 0.5802 & 0.3192 \\
$(-30,5)$ & 1.0578 & 0.8487 & 0.5849 & 0.3207 \\
$(+60,30)$ & 1.0456 & 0.8398 & 0.5732 & 0.3169 \\
$(+100,30)$ & 1.0422 & 0.8372 & 0.5704 & 0.3159 \\
\hline
\end{tabular}}
\end{table*}

\subsection{\texorpdfstring{Independent stacked-likelihood calibration}{Independent stacked-likelihood calibration}}
\label{app:stack_null}
\begin{figure*}
\centering
\includegraphics[width=.94\textwidth]{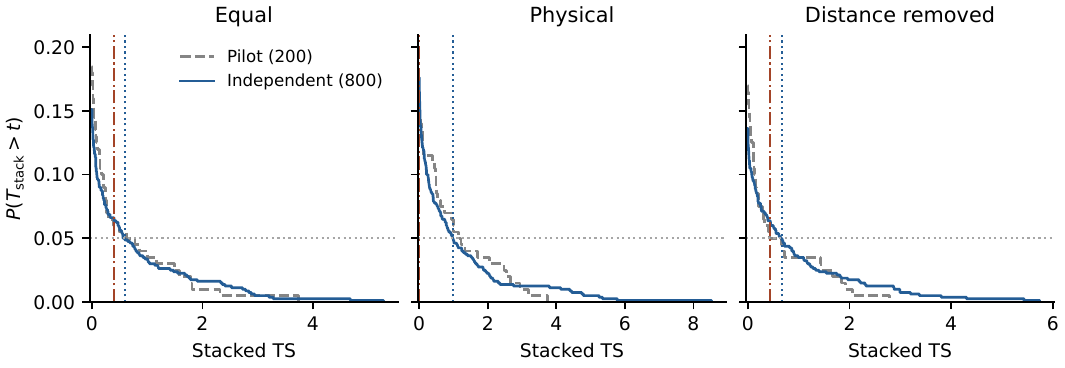}
\caption{Empirical strict-exceedance fractions of the three stacked statistics in the pilot (200, gray dashed) and independent (800, blue solid) background ensembles. The gray horizontal line marks 5\%; the blue vertical dotted line gives the independent empirical threshold and the red dash-dotted line denotes the observed TS. The strict-exceedance representation displays the zero-TS atom without fitting a continuous null law. The reported Monte Carlo probabilities use the inclusive-tail rank with the finite-ensemble correction.}
\label{fig:appendix_null}
\end{figure*}

The stacked likelihoods were initially calibrated with 200 background realizations and subsequently with a disjoint 800-realization ensemble. Figure~\ref{fig:appendix_null} compares the empirical upper tails. The zero-TS fractions in the two ensembles are 81.5 and 84.9\% (equal), 83.5 and 82.4\% (physical), and 83.0 and 86.4\% (distance removed). Applying the preliminary 200-trial thresholds to the independent ensemble gives false-positive fractions of 33/800, 34/800 and 40/800, respectively; their pointwise 95\% exact binomial intervals contain 5\%. We use the 800-trial ensemble, rather than a pooled ensemble, for the final stacked probabilities and recovery counts. The original source calibration and population null remain unchanged.

\subsection{\texorpdfstring{Paired temporal mismatch}{Paired temporal mismatch}}
\label{app:timing_extra}
\begin{figure*}
\centering
\includegraphics[width=.94\textwidth]{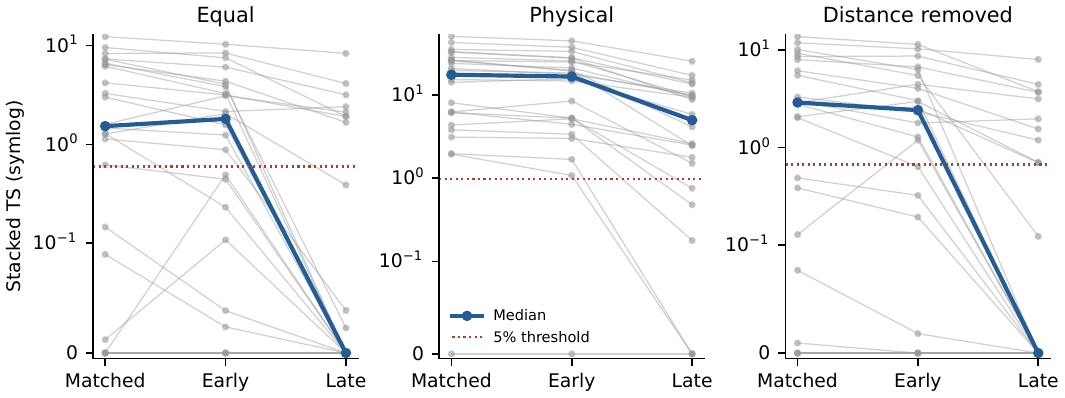}
\caption{Paired stacked test statistics for the 24 background and signal realizations under the matched, early and late profiles. Gray connected points represent individual paired realizations, blue points show medians, and red dotted lines give the independent nominal 5\% thresholds. The symmetric-log scale preserves zero TS (linear scale near zero). The early arm has $(\Delta t,\sigma_t)=(-30,5)$ d and the late arm $(+60,30)$ d; the matched arm has $(0,30)$ d.}
\label{fig:appendix_timing}
\end{figure*}

The matched, early and late arms in Table~\ref{tab:physical_arms} share the same detected counts, energies and reconstructed directions. Only the arrival time and corresponding azimuth are changed. Figure~\ref{fig:appendix_timing} displays the paired TS values of all three stacks. For the physical stack the medians are 17.60, 16.73 and 5.00, respectively; the late arm has a smaller TS than the matched arm in 23/24 realizations, with one tie. The physical stack remains above its 5\% threshold in 18/24 late realizations, despite the reduced TS. These fixed-detected-event experiments quantify mismatch for the tested profiles, rather than the full effect of changing a physical emission model. The equal-emitted-energy expectations for these profiles are provided separately in Table~\ref{tab:response_spectral}.

\subsection{\texorpdfstring{Distance and residual detector response in optical space}{Distance and residual detector response in optical space}}
\label{app:response_map}
\begin{figure*}
\centering
\includegraphics[width=.92\textwidth]{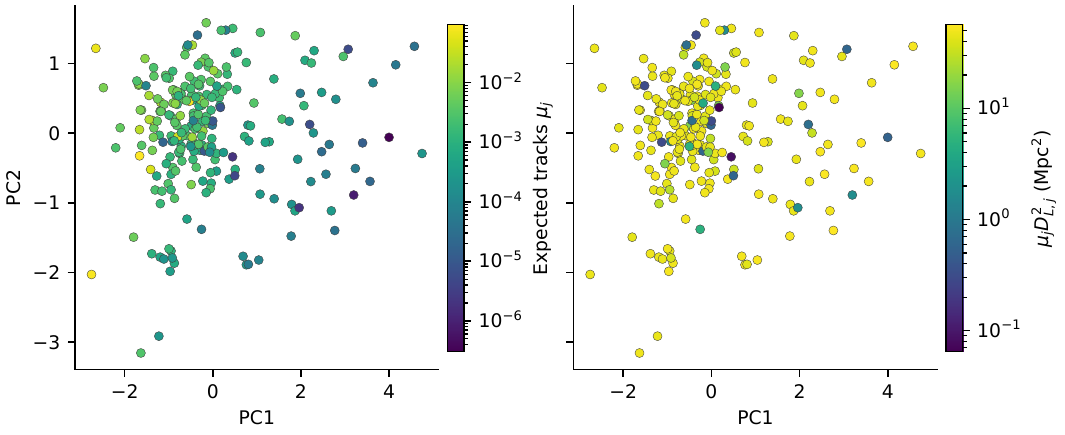}
\caption{Expected tracks $\mu_j$ (left) and distance-removed response $\mu_jD_{L,j}^2$ (right) for the 241 catalogue sources, at equal $10^{48}$ erg per source with the reference spectrum and temporal profile. Colors use separate logarithmic scales. The same frozen coordinates and source membership are used in both panels.}
\label{fig:appendix_response}
\end{figure*}

Figure~\ref{fig:appendix_response} shows the expected detected counts at the reference energy and the residual response $R_j=\mu_jD_{L,j}^2$ on the same frozen PC1--PC2 coordinates. Table~\ref{tab:response_corr} reports the Spearman coefficients of these quantities, the residual after division by the livetime fraction $f_{\rm live,j}$, luminosity distance, uptime and declination. The substantial PC1 gradient in the detected counts is largely absent after geometric dilution is removed. The remaining response includes the redshifted spectrum, effective area and uptime; it is not a correction for the optical selection function or a measurement of intrinsic emission.
\begin{table}
\centering
\caption{Descriptive Spearman correlations in the frozen optical representation.}
\label{tab:response_corr}
{\begin{tabular}{lrr}
\hline
Quantity & PC1 & PC2 \\
\hline
$\mu_j$ & -0.576 & +0.325 \\
$D_{L,j}$ & +0.590 & -0.407 \\
$\mu_jD_{L,j}^2$ & +0.056 & -0.145 \\
$\mu_jD_{L,j}^2/f_{\rm live,j}$ & +0.053 & -0.153 \\
$f_{\rm live,j}$ & +0.004 & -0.001 \\
Declination & -0.034 & -0.010 \\
\hline
\end{tabular}}
\end{table}

\vspace{2pt}\nopagebreak[4]
\subsection{\texorpdfstring{Numerical robustness of calibrated marks}{Numerical robustness of calibrated marks}}
\label{app:marks_numerical}
We repeat the rank transformation and the three population tests after replacing negative numerical TS values (86 of 482,000 calibration entries and 566 of 2,410,000 global entries, all within $10^{-15}$ of zero) by zero in the data and both ensembles. The global probabilities change from $(0.5393,0.8523,0.3258)$ to $(0.5338,0.8601,0.3293)$ for $(\Tlocal,\Tgrad,\Tsubtype)$, respectively. The conclusion is unchanged. We retain the original rank transformation and frozen graph.

\end{document}